\documentclass[11pt,a4paper,reqno]{amsart}

\usepackage[T1]{fontenc}
\usepackage[utf8]{inputenc}
\usepackage[british]{babel}
\IfFileExists{lmodern.sty}{\usepackage{lmodern}}{}
\usepackage{amssymb}
\usepackage[margin=30mm]{geometry}

\usepackage{graphicx,booktabs,placeins}
\IfFileExists{microtype.sty}{\usepackage{microtype}}{}
\IfFileExists{xurl.sty}{\usepackage{xurl}}{\usepackage{url}}
\usepackage[unicode,hidelinks,bookmarksnumbered]{hyperref}
\hypersetup{
  pdftitle={Kinetic Theory of Active Particles with Sub-Cellular Messengers: A Multiscale Mediator Framework with Application to Tumour-Immune Bistability},
  pdfauthor={Juan Calvo, Rene Fabregas, Juan Soler, Elena Torres},
  pdfkeywords={kinetic theory of active particles, tumour-immune competition, bistability, saddle-node bifurcation}}
\newcommand{\doi}[1]{\href{https://doi.org/#1}{\nolinkurl{doi:#1}}}
\numberwithin{equation}{section}
\newtheorem{proposition}{Proposition}[section]
\theoremstyle{remark}
\newtheorem{remark}[proposition]{Remark}
\newcommand{\R}{\mathbb R}
\newcommand{\p}{\partial}
\newcommand{\vf}{\varphi}
\newcommand{\bx}{\boldsymbol{x}}
\newcommand{\bv}{\boldsymbol{v}}
\newcommand{\F}{\mathbf{F}}
\newcommand{\cA}{\mathcal{A}}
\newcommand{\cB}{\mathcal{B}}
\newcommand{\cC}{\mathcal{C}}
\newcommand{\cD}{\mathcal{D}}
\newcommand{\cL}{\mathcal{L}}
\newcommand{\cP}{\mathcal{P}}
\newcommand{\cS}{\mathcal{S}}
\newcommand{\cT}{\mathcal{T}}

\title[Tumour--Immune Bistability and Subcellular Messengers]
{Multiscale Kinetic Modelling of Tumour--Immune
Bistability Mediated by Subcellular Messengers}

\author[J. Calvo]{Juan Calvo}
\author[R. Fabregas]{Rene Fabregas}
\author[J. Soler]{Juan Soler}
\author[E. Torres]{Elena Torres}
\address{Department of Applied Mathematics and Modeling Nature (MNat) Research Unit,
Faculty of Sciences, University of Granada, 18071 Granada, Spain}
\email{juancalvo@ugr.es, rfabregas@ugr.es, jsoler@ugr.es, eletorres@ugr.es}

\AtBeginDocument{%
  \let\AMSmaketitle\maketitle
  \renewcommand{\maketitle}{\AddToHookNext{env/abstract/after}{\AMSmaketitle}}%
}

\begin{document}
\maketitle
\begin{abstract}
Active particles can influence one another through messengers that they produce and to which
they respond. Within the kinetic theory of active particles, we couple the activity
distributions of the populations to balance equations for the concentrations of these
messengers. We study how this coupling affects tumour--immune competition when transforming
growth factor beta (TGF-$\beta$) favours tumour growth and suppresses the immune response.

A formal monokinetic closure gives a system of three ordinary differential equations for
tumour cells, activated T cells and TGF-$\beta$. We prove global existence, nonnegativity and
ultimate boundedness for the reduced system. With the other parameters fixed at their
baseline values, two saddle-node bifurcations delimit an interval of messenger clearance
rates in which two locally asymptotically stable positive equilibria coexist with a saddle.
The stable
equilibria correspond to control at low tumour burden and to tumour escape. With the same
cellular parameters, the messenger-free system has a unique positive equilibrium, which
attracts all solutions with positive initial tumour density. We relate this change in the
equilibrium diagram to the constitutive interaction laws and examine the dependence of the
outcome on the initial populations.
\end{abstract}

\par\normalsize

\section{Introduction}\label{Sec:1}

The kinetic theory of active particles (KTAP) has progressively developed into a general
mathematical framework for modelling large systems of interacting living or adaptive
entities~\cite{BBGO17,BBF26}. A distinctive feature of this approach is the way in which one
passes from individual behaviour to collective evolution. One starts by identifying the
internal state of an individual, described by a variable called the \emph{activity}, and the
mechanisms by which individuals influence one another. The evolution equation for the
distribution of activities is then obtained by balancing the gains and losses due to these
interactions.

An encounter may change the state of either individual, give rise to new individuals or lead
to the disappearance of one of them. Even within the same population, individuals may respond
quite differently to a given stimulus. Consequently, two populations of the same size may
have quite different effects on their surroundings. The choice of the activity variable and
of the interaction laws is central to the modelling of this heterogeneity.

This strategy has proved fruitful in the study of biological systems~\cite{ADKV21,BD06,EG20},
social and behavioural dynamics~\cite{ABG16,BD10}, evolutionary
economics~\cite{BDKV20,DKLP17}, collective motion~\cite{ALBI19,BGQR22,BH17} and, more
recently, collective decision processes in scientific machine learning~\cite{BFLT26}.

In many of these applications a further question arises. How does one describe the action of
an individual on others with which it may never come into direct contact? A cell, for
instance, may secrete a cytokine that influences other cells for as long as it remains in the
medium. In a social system, information collected from a population may be disseminated
selectively and influence subsequent decisions. In both examples, the active particles
contribute to the production of a signal and respond to the signal that reaches them.

We shall refer to the entities carrying this signal as \emph{messengers}. Their production,
persistence and eventual disappearance are part of the dynamics of the system. In the
cellular example, even complete knowledge of the present cell populations need not determine
the concentration of the cytokine. One also needs to know how much has been secreted in the
past and how rapidly it has been removed.

Related questions arise in recent multiscale developments of KTAP. Burini and
Knopoff~\cite{BK26a,BK26c} have studied molecular messengers in viral--immune competition and
proposed a general kinetic description of interactions across scales. Burini, Knopoff and
Serrano~\cite{BK26b} have developed a related model for the immune response in coeliac
disease. We consider a spatially homogeneous setting in which the active populations retain
their activity distributions, while each messenger population is represented by its total
concentration. A single messenger may be produced by several populations and have different,
even opposing, effects on them.

Our application concerns tumour--immune competition mediated by transforming growth factor
beta (TGF-$\beta$). The effects of this cytokine depend on the cellular context and the stage
of tumour progression~\cite{Bat19,Li06}. We consider a regime in which TGF-$\beta$ favours
tumour growth and impairs the response of activated T cells. Kinetic models have been used to
investigate tumour heterogeneity and therapy response~\cite{CDKS23,EG20}, and models of
intracellular signalling have identified bistable switches in the response to
TGF-$\beta$~\cite{TZX13}. At the population level, the effects of TGF-$\beta$ on immune
evasion and vaccine response have been studied in systems of ordinary differential
equations~\cite{AJK04,WL12}.

The mathematical programme developed here has two complementary components. First, we derive
the coupled balances for the active populations and the messengers, and examine which
properties of the interaction laws enter the equations for the population sizes and mean
activities. We then follow these laws through a formal closure to a system of ordinary
differential equations for tumour cells, activated T cells and TGF-$\beta$. The killing term
provides a useful test of this closure. For the constitutive laws adopted here, we show that
a single T-cell activity cannot reproduce both the leading term at low tumour density and the
saturation level of the response of a heterogeneous population.

The link between the two descriptions is particularly apparent when one varies the clearance
rate of TGF-$\beta$. This parameter enters only the messenger balance. Yet, with the other
parameters fixed at the values of Table~\ref{tab:params}, it determines an interval bounded
by two saddle-node bifurcations. Throughout this interval a stable equilibrium with a low
tumour burden coexists with a stable equilibrium at high tumour burden. We establish the
equilibrium count and determine local stability in the three-dimensional system. For
comparison, we retain the same laws for cellular growth, competition and immune killing and
remove the messenger feedback. The resulting system has a single positive equilibrium at low
tumour density. This comparison allows us to identify the contribution of the feedback to
bistability for the constitutive laws and parameters considered here.

Section~\ref{Sec:2} describes the modelling assumptions. In Section~\ref{Sec:3} we derive the
kinetic and messenger balances and discuss their moments. Section~\ref{Sec:4} deals with
tumour--immune competition, the closure and the dynamics of the reduced system.
Section~\ref{Sec:5} discusses the scope of the model and possible extensions.
Appendix~\ref{app:folds} gives the equilibrium count and the stability analysis for the
baseline parameters.

\section{Conceptual rationale for multiscale model derivation}\label{Sec:2}

In a cellular system, direct contact and exposure to a soluble factor may both affect the
same cell. The two mechanisms call for different descriptions, since the factor can remain in
the medium after the cells that produced it have disappeared.

\subsection{Phenomenology and scales of description}\label{Sec:2.1}

We consider a large system of interacting entities, hereafter called \emph{active particles}
or \emph{a-particles}, organised into functional subsystems (FSs). Each subsystem groups
particles that play a comparable role in the collective evolution. Particles belonging to the
same FS may differ from one another, but they are described by the same set of microscopic
variables.

At the microscopic level, each a-particle is characterised by an internal variable, called
its \emph{activity}, which encodes the trait most relevant to the dynamics under
consideration. Depending on the application, this variable may represent activation state,
aggressiveness, opinion, strategy, or some other internal degree of freedom. We therefore
describe each population by its size and its distribution over the activity space.

We also introduce \emph{messengers}, grouped into messenger functional subsystems (MFSs). In
biological applications these may be cytokines, chemokines or other signalling molecules. In
other contexts they may represent signals carrying information about the environment. We
assign a single characteristic activity, the \emph{sub-microscopic activity}, to each MFS and
follow its total density in time.

It is useful to distinguish the scale of a process from the level of detail at which we
describe it. In the cellular example, we retain the distribution of cell activities. At the
molecular scale, a single concentration suffices for each species, whose characteristic
activity is fixed.

This choice entails no assumption on the relative time scales. A messenger may be cleared
rapidly on the time scale of population growth, or it may persist long enough to influence
successive generations of active particles. This distinction will be relevant when we discuss
macroscopic reductions.

\subsection{Interaction mechanisms and mediated dynamics} \label{Sec:2.2}

An a-particle acquires information from other particles and from the messengers present in
its interaction domain. In a spatial model this domain may depend on geometry, visibility or
sensitivity. In the homogeneous setting considered here, the information available to the
particle is drawn from the activity distributions and the messenger concentrations.

We distinguish two stages in an interaction. The first is a stage of \emph{perception}, or
information acquisition, which determines the particles an individual can encounter, the
frequency of these encounters and the messengers to which it is sensitive. The second is a
stage of \emph{response}. Given an encounter, its outcome may depend both on the activity of
the individual and on the state of its interaction partner.

An encounter with another a-particle or with a messenger may give rise to
\begin{itemize}
\item a conservative transition, in which the particle changes activity and the population
size is preserved,
\item proliferation, as in the clonal expansion of an immune population, or
\item destruction, as in the elimination of a tumour cell by an immune cell.
\end{itemize}

These mechanisms need not act independently over time. An immune cell, for example, may
change its activation state upon exposure to a signal. This event leaves the number of immune
cells unchanged but may affect the outcome of a subsequent encounter with a tumour cell. A
description in terms of population sizes alone loses this information unless the dependence
on activity can be accounted for in the population equations.

At the messenger scale the balance is simpler. An a-particle may produce messengers at a rate
that depends on its activity. Since all messengers in an MFS share the same activity, there
is no redistribution in that variable. Production and clearance determine the concentration,
which in turn affects the response of the a-particles. The emitting and responding particles
may belong to the same FS or to different FSs.

\subsection{From the interaction mechanisms to the model}\label{Sec:2.3}

\begin{figure}[!htbp]
\centering
\includegraphics[width=.90\linewidth]{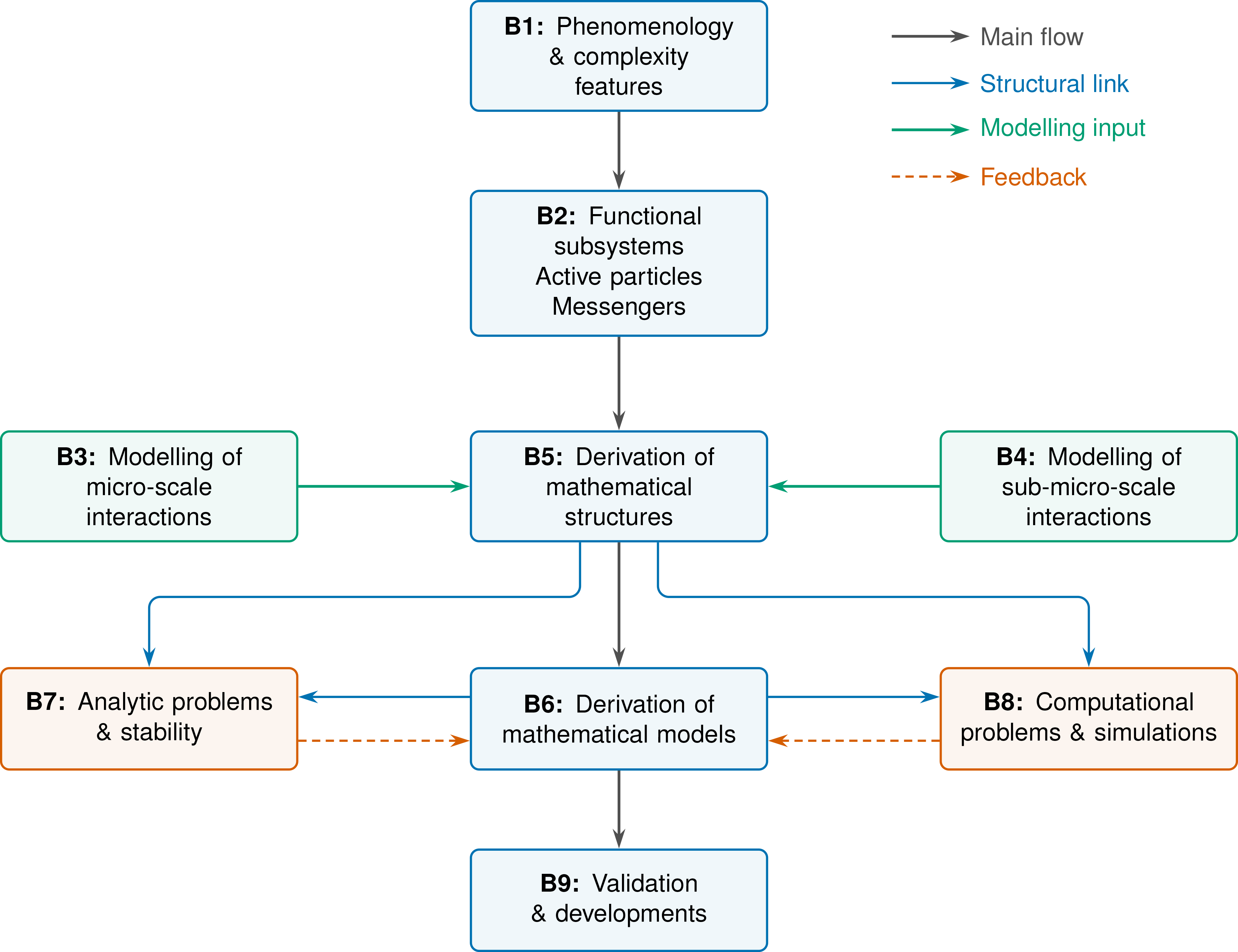}
\caption{Modelling strategy. The central column runs from the phenomenological description to
validation. Blocks B3 and B4 specify the interactions at the two scales. The dashed arrows
indicate how analysis and simulation can lead to changes in the model.}
\label{rationale}
\end{figure}

Figure~\ref{rationale} summarises the steps in the derivation of the model.

The first step is the \emph{phenomenological interpretation} of the system. In B1 one selects
the features of the system to be retained~\cite{BBGO17}. In B2 one identifies the relevant
functional subsystems and specifies their state variables. For instance, a signal produced by
several cell types calls for a single MFS if the response to that signal is independent of
its cellular origin.

The second step is the \emph{modelling of interactions} at the two scales (B3--B4). One
prescribes how active particles interact with one another, how they produce or respond to
messengers and which of these processes modify activities or population sizes. Inserting
these mechanisms into the balance equations leads to the \emph{general mathematical
structure} (B5) of Section~\ref{Sec:3}.

Several constitutive laws may be compatible with the same phenomenological description.
Knowing that an activated T cell can destroy a tumour cell, for example, still leaves open
how the frequency of encounters depends on tumour density. The choice of rates and transition
probabilities for a given application, together with the initial data, leads to a
\emph{specific model} (B6).

The two parallel steps of \emph{analysis} and \emph{simulation} (B7--B8) may in turn suggest
refinements of the constitutive assumptions. In Section~\ref{Sec:4} we use both to examine
the regimes of tumour control and escape for illustrative parameter values. The last step,
\emph{validation} (B9), would require comparison with observations and lies beyond the scope
of the present study.

\section{Derivation of multiscale mathematical structures}\label{Sec:3}

We now carry out steps B2--B5 of Figure~\ref{rationale} for a spatially homogeneous system.
We first specify the state variables and the interaction operators, and then derive the
coupled balance equations. Spatial dependence is discussed in Section~\ref{Sec:5.1}.

\subsection{Representation of the system}\label{Sec:3.1}

Since we restrict ourselves to the spatially homogeneous case, time $t\ge0$ is the only
independent macroscopic variable. We write $\R_+=[0,\infty)$ and denote the activity domain
by $D_u\subset\R$. Throughout this section, the indices $i,k=1,\ldots,n$ refer to the active
subsystems and $j=1,\ldots,m$ to the messenger subsystems. Several active subsystems may
produce the same messenger, as in Section~\ref{Sec:4}, and a given population may respond to
several messengers.

At time $t\ge0$, the state of the $i$-th active subsystem is given by the nonnegative
distribution function
\begin{equation}\label{active}
 f_i(t,u), \qquad u\in D_u,\quad i=1,\ldots,n.
\end{equation}
We assume that $D_u$ is measurable and that $f_i(t,\cdot)$ has finite mass and finite first
absolute moment. The zeroth moment $n_i$, the first
moment $m_i$ and the mean activity $a_i$ are given by
\begin{equation}\label{moments}
 n_i(t)=\int_{D_u} f_i(t,u)\,du,\qquad
 m_i(t)=\int_{D_u}u f_i(t,u)\,du,\qquad
 a_i(t)=\frac{m_i(t)}{n_i(t)},
\end{equation}
where the last expression is defined for $n_i(t)>0$. Thus $n_i$ is the population size, and
$f_i$ need not be normalised to one. For a measurable subset $E\subset D_u$, the integral of
$f_i$ over $E$ gives the size of the subpopulation with activities in $E$. Only after
division by $n_i(t)>0$ do we obtain the probability that a particle drawn at random from this
FS has activity in $E$.

We denote the densities of the messenger subsystems by
\begin{equation}\label{messengers}
 \vf_j(t)\ge0,\qquad j=1,\ldots,m.
\end{equation}
Each MFS has a prescribed sub-microscopic activity $w_j$. Together, \eqref{active}
and~\eqref{messengers} give a hybrid description, mesoscopic for the active particles and
macroscopic for the messengers.

\subsection{Modelling of interactions}\label{Sec:3.2}

We distinguish interactions among a-particles, the action of messengers on a-particles, and
the production and decay of messengers. Square brackets indicate dependence on distributions
or concentrations. Round brackets refer to the states involved in an interaction.

\emph{Interactions among a-particles.}
Following the usual terminology of KTAP, we distinguish three statistical roles in the
description of a binary encounter. The \emph{test} particle specifies the state $u$ whose
balance is being evaluated. A \emph{candidate} particle in state $u_*$ may acquire the state
$u$ upon interaction with a \emph{field} particle in state $u^*$. To evaluate the loss from
$u$, we consider the same encounter with the candidate initially in state $u$.

We first describe encounters that preserve the number of particles in each FS. The word
\emph{conservative} will always be used in this sense. There is no requirement that the sum
of the activities be preserved.

A conservative interaction between a candidate particle in the $i$-th FS and a field particle
in the $k$-th FS is modelled by the transition operator
\begin{equation}\label{transition}
\cT_{ik}[f_i,f_k](u^*,u_*\!\to\! u)
=
\eta_{ik}[f_i,f_k](u_*,u^*)\,
\cA_{ik}[f_i,f_k](u_*\!\to\! u\,|\,u_*,u^*)\!
f_i(t,u_*)\! f_k(t,u^*),
\end{equation}
where $\eta_{ik}\ge0$ is the encounter rate and $\cA_{ik}$ is the conditional probability law
of the post-interaction activity. For an absolutely continuous law, its density satisfies
\begin{equation}\label{A-normalization}
\int_{D_u}
\cA_{ik}[f_i,f_k](u_*\to u\,|\,u_*,u^*)\,du
=1.
\end{equation}
We also allow probability kernels with atoms. In that case $\cA_{ik}(\cdots)\,du$ is read as
a measure in the outgoing activity, and the gain is understood in the weak sense. In
particular, the identity transition is the point mass at $u_*$. The same convention applies
to messenger-induced transitions.

Integration of~\eqref{transition} in $u_*$ and $u^*$ gives the gain at $u$ due to field
particles in the $k$-th FS. By~\eqref{A-normalization}, the corresponding loss integrand is
\begin{equation}\label{loss_active}
\cL_{ik}[f_i,f_k](u,u^*)
=
\eta_{ik}[f_i,f_k](u,u^*)\,f_i(t,u)\,f_k(t,u^*).
\end{equation}
Indeed, the loss counts encounters of particles initially in state $u$, whatever their
outgoing activity. An encounter that leaves the activity unchanged contributes equally to
gain and loss. This explains why the transition probability no longer appears
in~\eqref{loss_active}.

Encounters may also generate or remove particles. We introduce the proliferative and
destructive operators
\begin{equation}\label{prolif_active}
\cP_{ik}[f_i,f_k](u,u^*)
=
\eta_{ik}[f_i,f_k](u,u^*)\,
p_{ik}[f_i,f_k](u,u^*)\,
f_i(t,u)\,f_k(t,u^*),
\end{equation}
and
\begin{equation}\label{dest_active}
\cD_{ik}[f_i,f_k](u,u^*)
=
\eta_{ik}[f_i,f_k](u,u^*)\,
d_{ik}[f_i,f_k](u,u^*)\,
f_i(t,u)\,f_k(t,u^*),
\end{equation}
where $p_{ik},d_{ik}\ge0$ describe proliferation and destruction, respectively.
In~\eqref{prolif_active}, the new particles inherit the activity of the parent. Allowing
offspring to have a different activity would require a further transition law.
In~\eqref{dest_active}, removal of a particle affects the balance of the $i$-th FS. The
effect of the encounter on the field population is specified separately. For instance, the
elimination of a tumour cell by an immune cell need not entail the loss of the latter.

\emph{Action of messengers on a-particles.}
The test and candidate particles again belong to the $i$-th FS. The role of the field
particle is now played by a messenger of the $j$-th MFS. Since all the messengers in this
subsystem have the same activity $w_j$, the factor $f_k(t,u^*)\,du^*$ in the encounter law is
replaced by the concentration $\vf_j(t)$. The analogue of~\eqref{transition} is
\begin{equation}\label{transition_messenger}
\cC_{ij}[f_i,\vf_j](w_j,u_*\to u)
=
\mu_{ij}(u_*,w_j)\,
\cB_{ij}[f_i,\vf_j](u_*\to u\,|\,u_*,w_j)\,
f_i(t,u_*)\,\vf_j(t),
\end{equation}
where $\mu_{ij}\ge0$ is the interaction rate and $\cB_{ij}\ge0$ is the transition probability
kernel, normalised by
\begin{equation}
\label{B-normalization}
\int_{D_u}
\cB_{ij}[f_i,\vf_j](u_*\to u\,|\,u_*,w_j)\,du
=1.
\end{equation}
The associated loss term is
\begin{equation}\label{loss_messenger}
\cL^M_{ij}[f_i,\vf_j](u,w_j)
=
\mu_{ij}(u,w_j)\,f_i(t,u)\,\vf_j(t).
\end{equation}

Messenger-induced proliferation and destruction of active particles are modelled by
\begin{equation}\label{prolif_messenger}
\cP^M_{ij}[f_i,\vf_j](u,w_j)
=
\mu_{ij}(u,w_j)\,
p^M_{ij}[f_i,\vf_j](u,w_j)\,
f_i(t,u)\,\vf_j(t),
\end{equation}
and
\begin{equation}\label{dest_messenger}
\cD^M_{ij}[f_i,\vf_j](u,w_j)
=
\mu_{ij}(u,w_j)\,
d^M_{ij}[f_i,\vf_j](u,w_j)\,
f_i(t,u)\,\vf_j(t),
\end{equation}
where $p^M_{ij}\ge0$ and $d^M_{ij}\ge0$. This distinction between mechanisms matters, for
example, when modelling suppression of an immune response. A decrease in the activity of
individual cells is described by the transition law $\cB_{ij}$. A loss of cells from the
active population is described by $\cD^M_{ij}$. The two mechanisms can have different
consequences even if the initial decrease in the response is the same.

\emph{Production and decay of messengers.}
The balance at the messenger scale involves two processes, production by the active particles
and natural decay or clearance. We neglect interactions among the messengers themselves.
Whereas the action of a messenger on a particle requires the messenger to be present, a cell
may secrete a signalling molecule into a medium initially free of that molecule. We therefore
take the source of the $j$-th messenger due to the $k$-th active population to be
\begin{equation}\label{production_messenger}
\cS_{jk}[f_k](w_j,u^*)=
\nu_{jk}(w_j,u^*)\,s_{jk}(w_j,u^*)\,f_k(t,u^*).
\end{equation}
Here $\nu_{jk}$ and $s_{jk}$ are nonnegative prescribed functions giving the rate of
production events and the mean amount released per event. This source is linear in $f_k$.
Dependence on $\vf_j$ could be included to describe saturation or feedback on secretion.
We take the clearance rate per unit concentration to be constant, so that the loss term in
the $j$-th messenger equation is $-\lambda_j\vf_j(t)$, with $\lambda_j\ge0$.

\subsection{Balance equations for the coupled system}\label{Sec:3.3}

Let $f=(f_1,\ldots,f_n)$ and $\vf=(\vf_1,\ldots,\vf_m)$. In the following formulas we omit
the arguments in square brackets when they are clear from the indices. We denote the
conservative part of the balance in the $i$-th FS by $\mathcal Q_i$ and the net contribution
of proliferation and destruction by $\mathcal R_i$. Thus
\begin{align}
\mathcal Q_i[f,\vf](u)
 &=\sum_{k=1}^n\int_{D_u}\!
 \left[\int_{D_u}\cT_{ik}(u^*,u_*\to u)\,du_*-\cL_{ik}(u,u^*)\right]du^*
 \notag\\
 &\quad+\sum_{j=1}^m\left[\int_{D_u}\cC_{ij}(w_j,u_*\to u)\,du_*
             -\cL^M_{ij}(u,w_j)\right], \label{eq:Q}\\
\mathcal R_i[f,\vf](u)
 &=\sum_{k=1}^n\int_{D_u}(\cP_{ik}-\cD_{ik})(u,u^*)\,du^*
 +\sum_{j=1}^m(\cP^M_{ij}-\cD^M_{ij})(u,w_j). \label{eq:R}
\end{align}
In~\eqref{eq:Q} the gain due to active particles involves integration over the activities of
both the candidate and the field particle. For the loss, the activity of the candidate is
already prescribed. The same reasoning applies to the terms induced by messengers, with one
fewer integration in each case since $w_j$ is fixed.

Summing the gains and losses at each activity and balancing production against clearance for
each messenger, we obtain
\begin{equation}\label{structure}
\begin{aligned}
 \p_t f_i(t,u)&=\mathcal Q_i[f,\vf](u)+\mathcal R_i[f,\vf](u),
    &&i=1,\ldots,n,\\
 \dot\vf_j(t)&=\sum_{k=1}^n\int_{D_u}\cS_{jk}[f_k](w_j,u^*)\,du^*
                -\lambda_j\vf_j(t), &&j=1,\ldots,m.
\end{aligned}
\end{equation}
The initial data are $f_i(0,\cdot)=f_i^0\ge0$ and $\vf_j(0)=\vf_j^0\ge0$. We assume that the
rates and kernels are measurable and nonnegative, that the transition laws
satisfy~\eqref{A-normalization} and~\eqref{B-normalization}, and that the integrals below are
absolutely convergent. These conditions suffice for the formal balances. A well-posedness
result would also require control of the dependence of the operators on $f$ and $\vf$.

\emph{Interpretation of the messenger balance.}
Let $P_j(t)$ denote the total production rate, given by the sum of the integrals in the
second equation of~\eqref{structure}. Variation of constants gives
\begin{equation}\label{eq:history}
 \vf_j(t)=e^{-\lambda_j t}\vf_j^0+
 \int_0^t e^{-\lambda_j(t-\tau)}P_j(\tau)\,d\tau .
\end{equation}
Substitution into the first equation of~\eqref{structure} gives an equivalent description in
terms of the active populations and their past production of messengers. For $\lambda_j>0$,
the weight of an earlier secretion event decreases exponentially with the time elapsed since
that event. Keeping $\vf_j$ as an unknown allows us to account for this dependence on the
past by means of a single differential equation for each MFS.

\subsection{Moment equations}\label{Sec:3.4}

We now examine which of the preceding mechanisms contribute to the equations for the
population sizes and which information is lost on passing to these equations.

\begin{proposition}[Balance of population sizes]\label{prop:zeroth-balance}
Under the preceding assumptions, the zeroth moments of any solution of~\eqref{structure} for
which differentiation under the integral is justified satisfy
\begin{equation}\label{eq:zeroth-balance}
 \dot n_i(t)=\int_{D_u}\mathcal R_i[f,\vf](u)\,du,\qquad i=1,\ldots,n.
\end{equation}
\end{proposition}

\begin{proof}
By the normalisations of the two transition laws,
\[
\begin{aligned}
 \int_{D_u}\cT_{ik}(u^*,u_*\to u)\,du &=\cL_{ik}(u_*,u^*),\\
 \int_{D_u}\cC_{ij}(w_j,u_*\to u)\,du &=\cL^M_{ij}(u_*,w_j).
\end{aligned}
\]
Integrating~\eqref{eq:Q} in $u$ and applying Fubini's theorem, we see that each gain cancels
the corresponding loss. Thus $\int_{D_u}\mathcal Q_i[f,\vf](u)\,du=0$, which
gives~\eqref{eq:zeroth-balance}.
\end{proof}

Writing out~\eqref{eq:zeroth-balance} in terms of the constitutive quantities gives
\[
\begin{aligned}
 \dot n_i={}&\sum_{k=1}^n\int_{D_u^2}
 \bigl(\eta_{ik}(p_{ik}-d_{ik})\bigr)(u,u^*)\,f_i(t,u)f_k(t,u^*)\,du\,du^*\\
 &+\sum_{j=1}^m\vf_j(t)\int_{D_u}
 \bigl(\mu_{ij}(p^M_{ij}-d^M_{ij})\bigr)(u,w_j)\,f_i(t,u)\,du .
\end{aligned}
\]
The absence of the transition laws from this expression has a simple interpretation. Moving a
particle from one activity class to another leaves $n_i$ unchanged at the time of the
transition. It can nevertheless alter subsequent growth if the two classes have different
rates of proliferation or destruction.

To follow the change in activity, let $A_{ik}(u_*,u^*)$ and $B_{ij}(u_*,w_j)$ be the
conditional means of the outgoing activity under $\cA_{ik}$ and $\cB_{ij}$, respectively.
Testing the first equation of~\eqref{structure} against $u$ gives, formally,
\begin{equation}\label{eq:first-balance}
\begin{aligned}
 \dot m_i={}&\sum_{k=1}^n\int_{D_u^2}
 [A_{ik}(u_*,u^*)-u_*]\,\cL_{ik}(u_*,u^*)\,du_*\,du^*\\
 &+\sum_{j=1}^m\int_{D_u}
 [B_{ij}(u_*,w_j)-u_*]\,\cL^M_{ij}(u_*,w_j)\,du_*\\
 &+\int_{D_u}u\,\mathcal R_i[f,\vf](u)\,du.
\end{aligned}
\end{equation}
For $n_i>0$ the mean activity satisfies $n_i\dot a_i=\dot m_i-a_i\dot n_i$. Hence the
contribution of proliferation and destruction to $n_i\dot a_i$ is
\[
 \int_{D_u}(u-a_i)\,\mathcal R_i[f,\vf](u)\,du .
\]
Thus the mean can change even in the absence of activity transitions. Preferential
proliferation of particles with above-average activity is one such mechanism.

\emph{Closure of the moment equations.}
The balances of $n_i$ and $\vf_j$ form a closed system whenever their right-hand sides are
determined by these variables. For instance, suppose that the products
$\eta_{ik}(p_{ik}-d_{ik})$ and $\mu_{ij}(p^M_{ij}-d^M_{ij})$ are independent of the particle
activities and depend on the distributions only through the population sizes. The terms in
the two sums for $\dot n_i$ then reduce to the corresponding coefficients multiplied by $n_i
n_k$ and $n_i\vf_j$, respectively. Closure follows if, in addition, $\nu_{jk}s_{jk}$ is
independent of the activity of the emitting particle.

Even a simple change in the production law may require an additional moment. If
$\nu_{jk}s_{jk}=a+b u^*$ is nonnegative on $D_u$, the contribution of the $k$-th population
to $P_j$ is $a n_k+b m_k$. In general, the equation for $m_k$ involves still further
information on the distributions. One may then retain higher moments or approximate the
relevant integrals in terms of a finite number of macroscopic quantities. We adopt the latter
approach in Section~\ref{Sec:4.2}.

\section{Application to tumour--immune competition}\label{Sec:4}

We now specialise the general structure of Section~\ref{Sec:3} to tumour--immune competition
in the presence of vaccine-induced immune activation. Two of the mechanisms involved act at
different scales. At the cellular scale, activated T cells encounter and destroy tumour
cells. At the signalling scale, both populations contribute to the production of TGF-$\beta$,
which in turn affects the two populations.

The interest of this application is twofold. It allows us to trace the dependence of the
population equations on the assumptions made about individual encounters. It also provides an
example in which changing the clearance rate of a single messenger alters the number and
stability of the positive equilibria. The parameter values are illustrative throughout.

\subsection{Immune competition, vaccines and immunotherapy}\label{Sec:4.1}

\emph{Phenomenological description.}
Cancer vaccines aim to stimulate the immune system so that recognition of tumour-associated
antigens elicits an effective cytotoxic response. In broad terms, the process involves
antigen capture and presentation by dendritic cells, T-cell activation and the subsequent
immune attack on tumour cells~\cite{RK17,WL12}.

Even in the presence of this response, tumour progression may persist. Two mechanisms of
immune escape illustrate the distinction between the scales introduced in
Section~\ref{Sec:2}. The first involves membrane-bound molecules. Binding of PD-L1 on tumour
cells to PD-1 on T cells can inhibit T-cell function upon direct contact. Such a mechanism
can be incorporated into an interaction law that depends on the phenotypic states of the two
cells.

\begin{figure}[!htbp]
\centering
\includegraphics[width=.65\linewidth]{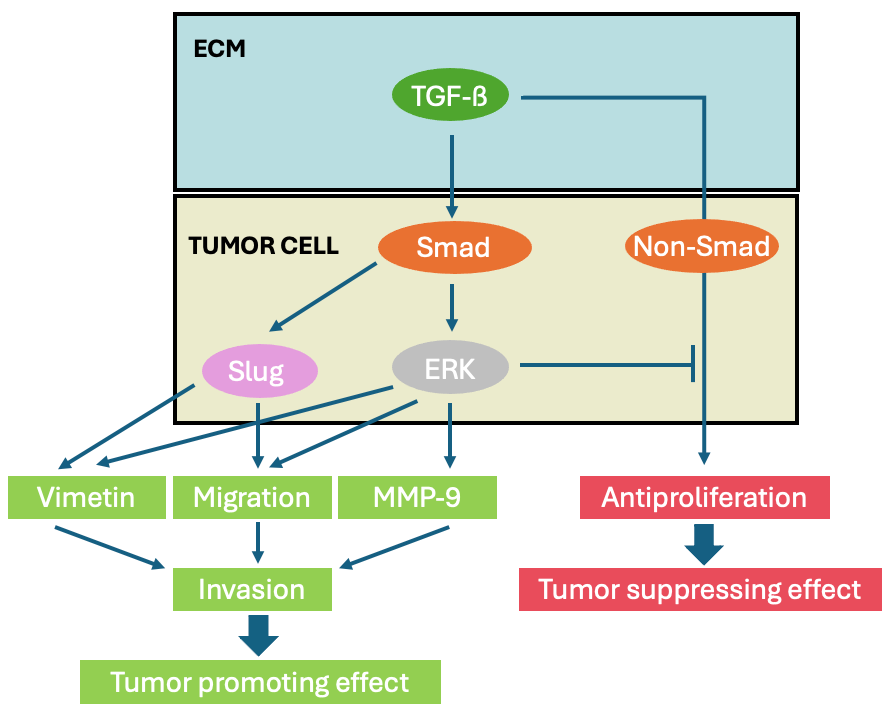}
\caption{Context-dependent effects of TGF-$\beta$. The diagram illustrates pathways
associated with invasion and inhibition of proliferation. The Smad and non-Smad labels are
schematic. For a related diagram in the context of cholangiocarcinoma, see Sritananuwat et
al.~\cite[Fig.~7]{Srit17} (\href{https://creativecommons.org/licenses/by/4.0/}{CC BY 4.0}).
The model represents the net effect on the cell populations.}
\label{fig:tgf}
\end{figure}

The second mechanism involves soluble factors. TGF-$\beta$, in particular, can act beyond the
immediate cell--cell contact~\cite{Bat19,Li06}. Its effects depend on the cellular context,
as illustrated in Figure~\ref{fig:tgf}. We consider a regime in which the net effect is to
favour tumour growth and suppress the response of activated T cells. We describe these
effects at the population level, without resolving the intracellular pathways shown in the
figure.

\emph{Representation within the multiscale framework.}
The distribution $f_1(t,u)$ describes tumour cells, with $u$ representing phenotypic traits
relevant to progression and immune evasion. For activated T cells, $f_2(t,u)$ describes the
distribution of activation and cytotoxic efficacy. We take $D_u\subset\R_+$. The population
sizes $n_1$ and $n_2$ are the zeroth moments in~\eqref{moments}.

At the messenger level, we introduce a single MFS associated with TGF-$\beta$, whose
concentration is denoted by $\vf_1(t)$. In order to isolate the contribution of this
messenger, we subsume other signalling pathways in the effective interaction laws. In
particular, we do not model checkpoint dynamics explicitly. All variables and parameters are
dimensionless. The kernels chosen below are independent of $w_1$, which we retain in the
notation to show how the model fits into~\eqref{structure}.

\emph{Derivation of the model.}
We take $n=2$ and $m=1$ in~\eqref{eq:Q}--\eqref{structure}. In addition to the encounter
terms, we include intrinsic sources $S_i$ for processes that occur without an explicit
interaction partner. The equations become
\begin{equation}\label{immune_model}
\begin{aligned}
 \p_t f_i(t,u)&=S_i[f_i](u)+\mathcal Q_i[f,\vf](u)+\mathcal R_i[f,\vf](u),
 \qquad i=1,2,\\
 \dot\vf_1(t)&=\sum_{k=1}^2\int_{D_u}\cS_{1k}[f_k](w_1,u^*)\,du^*
              -\lambda_1\vf_1(t).
\end{aligned}
\end{equation}

\emph{Interpretation of the interaction operators.}
There are several ways of representing a given cellular response in~\eqref{immune_model}.
Changes in T-cell activation upon contact with tumour cells would enter $\mathcal Q_2$
through $\cT_{21}$ and $\cL_{21}$. A change in activation induced by TGF-$\beta$ would enter
the same balance through $\cC_{21}$ and $\cL^M_{21}$. Both mechanisms redistribute cells
among activity classes. In contrast, immune-mediated killing of tumour cells contributes to
$\mathcal R_1$ through $\cD_{12}$, and loss of cells from the activated T-cell population due
to the messenger contributes to $\mathcal R_2$ through $\cD^M_{21}$.

\emph{Constitutive choices.}
Several choices of kernels may lead to the same population equations. We represent
suppression by a loss from the activated T-cell population and take both $\cA_{ik}$ and
$\cB_{i1}$ to be identity transitions, so that $\mathcal Q_i=0$. Recruitment and
activity-dependent growth and loss may still change the distribution of activities. All
proliferative and destructive kernels not specified below are set equal to zero.

The intrinsic source terms are chosen in the form
\begin{equation}\label{reaction_terms}
\begin{aligned}
 S_1[f_1](u)&=r_1(u)f_1(t,u),\\
 S_2[f_2](u)&=\sigma_2(u)-\mu_2(u)f_2(t,u).
\end{aligned}
\end{equation}
Here $r_1(u)>0$ is the intrinsic net growth rate of tumour cells, $\sigma_2\in L^1(D_u)$ is a
nonnegative recruitment profile with positive integral and finite first moment, and
$\mu_2(u)>0$ is the natural death
rate of activated T cells. Vaccination enters the model only through sustained recruitment in
$\sigma_2$. We distinguish the total influx of activated cells from the distribution of their
activities upon recruitment. This distinction will be useful when we pass to the macroscopic
equations.

Within the tumour population, competition for resources can lead to cell loss. With a
constant encounter rate $\eta_{11}=\eta_1>0$ and destruction kernel $d_{11}=d_1>0$, we have
\[
 \cD_{11}[f_1,f_1](u,u^*)=\eta_1 d_1 f_1(t,u)f_1(t,u^*).
\]
Integrating over $u^*$ and subtracting this loss from $S_1$ gives
\[
 r_1(u) f_1(t,u)\left(1-\frac{n_1(t)}{K_1(u)}\right),
 \qquad K_1(u)=\frac{r_1(u)}{\eta_1d_1}.
\]
The carrying capacity at a given activity thus inherits the dependence of $r_1$ on $u$.

For encounters between tumour cells and activated T cells, we distinguish the frequency of
encounters from the effectiveness of an encounter in eliminating a tumour cell. With $v$
denoting T-cell activity, introduce the two saturating functions
\[
 h(v)=\eta_0\frac{v}{1+v},\qquad
 k(v)=\widetilde\alpha\frac{v}{g+v},
 \qquad \eta_0,\widetilde\alpha,g>0.
\]
The function $h$ describes the effect of T-cell activity on the encounter rate and $k$ its
effect on killing efficacy. We further assume that, at low tumour density, individual targets
are less readily detected. We model this effect by including a factor $n_1$ in the encounter
rate and set
\begin{equation}\label{eq:killing}
 \eta_{12}[f_1,f_2](u,u^*)=h(u^*)n_1,\qquad
 d_{12}[f_1,f_2](u,u^*)=\frac{k(u^*)}{1+h(u^*)n_1^2}.
\end{equation}
The denominator in $d_{12}$ limits the number of targets that a T cell can destroy per unit
time. Indeed, it has the form $1+\eta_{12} n_1$. With an encounter rate independent of tumour
density, say $\eta_{12}=h(v)$, the same prescription would give a loss per T cell of
$k(v)h(v)n_1/(1+h(v)n_1)$, a Holling type~II response. With~\eqref{eq:killing}, one factor of
$n_1$ comes from the encounter rate and the other from integration against the tumour
distribution. Thus
\begin{equation}\label{eq:killing-integral}
 \int_{D_u^2}\cD_{12}[f_1,f_2](u,u^*)\,du\,du^*
 =\int_{D_u} k(v)\frac{h(v)n_1^2}{1+h(v)n_1^2} f_2(t,v)\,dv .
\end{equation}
For each $v>0$ the response is now of Holling type~III. The two choices have the same
limiting killing rate $k(v)$ at high tumour density but differ in their behaviour when tumour
cells are scarce.

For messenger-induced tumour growth and T-cell suppression we take constant encounter rates
$\mu_{11},\mu_{21}>0$ in~\eqref{prolif_messenger} and~\eqref{dest_messenger}, and set
\[
 p^M_{11}[f_1,\vf_1](u,w_1)=\frac{\widetilde\beta}{1+\vf_1},\qquad
 d^M_{21}[f_2,\vf_1](u,w_1)=\frac{\widetilde\gamma}{1+\vf_1},
 \qquad \widetilde\beta,\widetilde\gamma>0 .
\]
The encounter terms already contain the factor $\vf_1$. The resulting per capita effects are
therefore proportional to $\vf_1/(1+\vf_1)$, a Michaelis--Menten response consistent with
finite receptor availability.

Finally, primary messenger production by the two populations is described by
\[
 \cS_{11}[f_1](w_1,u^*)=\delta_1 f_1(t,u^*),\qquad
 \cS_{12}[f_2](w_1,u^*)=\delta_2 f_2(t,u^*),
\]
with $\delta_1>0$ and $\delta_2\ge0$. Integration in $u^*$ gives the total production rate
$\delta_1n_1+\delta_2n_2$.

\subsection{Macroscopic closure and qualitative dynamics}\label{Sec:4.2}

\emph{From the kinetic balances to the population equations.}
Before introducing an approximation, it is useful to write out the exact balances for the two
cell populations. Denote by $\mathcal K(n_1,f_2)$ the integral on the right-hand side
of~\eqref{eq:killing-integral}. Proposition~\ref{prop:zeroth-balance}, with the intrinsic
terms in~\eqref{reaction_terms} added, gives
\begin{equation}\label{eq:before-closure}
\begin{aligned}
 \dot n_1&=\int_{D_u} r_1(u)f_1(t,u)\,du-\eta_1d_1 n_1^2
 -\mathcal K(n_1,f_2)+\mu_{11}\widetilde\beta\,n_1\frac{\vf_1}{1+\vf_1},\\
 \dot n_2&=\int_{D_u}\sigma_2(u)\,du-\int_{D_u}\mu_2(u)f_2(t,u)\,du
 -\mu_{21}\widetilde\gamma\,n_2\frac{\vf_1}{1+\vf_1}.
\end{aligned}
\end{equation}
The messenger balance already closes in terms of $n_1,n_2$ and $\vf_1$. So do the competition
term and the two terms describing the action of the messenger on the cells. Three quantities
in~\eqref{eq:before-closure} still depend on the activity distributions, namely the intrinsic
growth of tumour cells, the natural loss of T cells and the immune-mediated killing of tumour
cells.

We choose fixed representative activities $\bar u_i\in D_u$, with $\bar u_2>0$, at which the
prescribed coefficients are finite. The monokinetic approximation reads
\begin{equation}\label{dirac_ansatz}
 f_i(t,u)\,du\ \simeq\ n_i(t)\,\delta_{\bar u_i}(du),\qquad i=1,2.
\end{equation}
Here $\delta_{\bar u_i}$ is the Dirac measure at $\bar u_i$. For each of the three
contributions just identified, we replace the weighted integral
$\int_{D_u}\psi(u)f_i(t,u)\,du$ by $n_i(t)\psi(\bar u_i)$. The prescribed recruitment profile
$\sigma_2$ is integrated directly.

Even if all the T cells initially had the same activity, recruitment with profile $\sigma_2$
would introduce cells with other activities. We therefore use~\eqref{dirac_ansatz} solely as
a formal moment closure. The representative activities are held fixed while the population
sizes and messenger concentration evolve.

Writing $X=n_1$, $T=n_2$ and $\varphi=\vf_1$, we obtain
\begin{equation}\label{ODE_macro}
\begin{aligned}
 \dot X&=rX\left(1-\frac{X}{K}\right)
          -\frac{\alpha X^2T}{g_1^2+X^2}
          +\frac{\beta X\varphi}{1+\varphi},\\[3pt]
 \dot T&=\sigma-\mu T-\frac{\gamma T\varphi}{1+\varphi},\\[3pt]
 \dot\varphi&=\delta_1 X+\delta_2 T-\lambda_1\varphi .
\end{aligned}
\end{equation}

In particular,~\eqref{eq:killing-integral} becomes $k(\bar u_2)X^2T/(h(\bar u_2)^{-1}+X^2)$.
The macroscopic coefficients are
\begin{equation}\label{micro_macro}
\begin{aligned}
 r&=r_1(\bar u_1), & K&=\frac{r}{\eta_1d_1},
 &\sigma&=\int_{D_u}\sigma_2(u)\,du, &\mu&=\mu_2(\bar u_2),\\
 \alpha&=k(\bar u_2), & g_1^2&=\frac{1}{h(\bar u_2)},
 &\beta&=\mu_{11}\widetilde\beta, &\gamma&=\mu_{21}\widetilde\gamma .
\end{aligned}
\end{equation}
The production and clearance coefficients $\delta_1,\delta_2,\lambda_1$ are unchanged. In
particular, $g_1$ is the tumour density at which the killing rate per T cell reaches half its
maximum. The carrying capacity $K$ refers to the tumour population in the absence of both
immune killing and messenger-induced growth.

The messenger acts on the tumour through two routes. It increases the growth rate directly
through the term proportional to $\beta$. It also increases the rate at which cells leave the
activated T-cell population, thereby weakening immune killing. Conversely, an increase in the
tumour population raises messenger production. The equilibrium analysis below examines how
this feedback depends on clearance.

\emph{Relation to population models.}
Rutter and Kuang~\cite{RK17} use a saturating killing term that is linear to leading order at
low tumour burden, for fixed T-cell density. With the choices in~\eqref{eq:killing}, the
corresponding loss is quadratic in $X$ near the origin. In particular, for bounded $T$ its
contribution to the per capita tumour growth rate tends to zero as $X\to0$. This difference
at low tumour burden will determine the stability of the tumour-free equilibrium.

\emph{Positivity and bounds.}
Throughout the analysis of~\eqref{ODE_macro} we assume
\[
 r,K,\alpha,g_1,\beta,\gamma,\sigma,\mu,\delta_1,\lambda_1>0,
 \qquad\delta_2\ge0 .
\]
For later use set $K_\beta=K(1+\beta/r)$ and define
\begin{equation}\label{Omega_set}
 \Omega=[0,K_\beta]\times[0,\sigma/\mu]\times
 \left[0,\frac{\delta_1K_\beta+\delta_2\sigma/\mu}{\lambda_1}\right].
\end{equation}

\begin{proposition}\label{prop:positivity}
For every initial state in $\R_+^3$, system~\eqref{ODE_macro} admits a unique global solution
in $C^1([0,\infty),\R_+^3)$. Moreover, $T(t)>0$ for $t>0$, and $X(t)>0$ if $X(0)>0$. The set
$\Omega$ is positively invariant and attracts every trajectory in $\R_+^3$.
\end{proposition}

\begin{proof}
The vector field is smooth on the open set $\varphi>-1$. Local existence and uniqueness
follow from the Cauchy--Lipschitz theorem. On the faces $X=0$, $T=0$ and $\varphi=0$ of the
nonnegative octant the corresponding components of the vector field are $0$, $\sigma$ and
$\delta_1X+\delta_2T$, respectively. The octant is therefore positively invariant. Since
$\dot X$ has a factor $X$, a solution starting with $X(0)>0$ remains positive in this
component. Also,
\[
 \dot T\ge\sigma-(\mu+\gamma)T,
\]
so scalar comparison gives $T(t)>0$ for positive times in the interval of existence.
Since \(0\le\varphi/(1+\varphi)\le1\), the first two equations of \eqref{ODE_macro} imply
\[
\dot X\le(r+\beta)X-\frac rK X^2,\qquad \dot T\le\sigma-\mu T.
\]
Set \(M_X:=\max\{X(0),K_\beta\}\) and \(M_T:=\max\{T(0),\sigma/\mu\}\). Scalar comparison
yields \(0\le X(t)\le M_X\) and \(0\le T(t)\le M_T\) on the maximal interval of existence.
The messenger equation then gives
\[
0\le\varphi(t)\le\max\left\{\varphi(0),\frac{\delta_1M_X+\delta_2M_T}{\lambda_1}\right\}.
\]
These bounds exclude finite-time blow-up and give positive invariance of $\Omega$ when the
initial state belongs to it.

The same comparisons imply
\[
\limsup_{t\to\infty}X(t)\le K_\beta,\qquad \limsup_{t\to\infty}T(t)\le\frac{\sigma}{\mu}.
\]
For each \(\varepsilon>0\), these bounds give \(X(t)\le K_\beta+\varepsilon\) and
\(T(t)\le\sigma/\mu+\varepsilon\) for all sufficiently large \(t\). Scalar comparison for the
messenger yields
\[
\limsup_{t\to\infty}\varphi(t)\le\frac{\delta_1(K_\beta+\varepsilon)+\delta_2(\sigma/\mu+\varepsilon)}{\lambda_1}.
\]
Letting $\varepsilon\downarrow0$ yields the upper endpoint of the third interval
in~\eqref{Omega_set}. It follows that
\[
 \operatorname{dist}\bigl((X(t),T(t),\varphi(t)),\Omega\bigr)\to0
 \qquad\text{as }t\to\infty .\qedhere
\]
\end{proof}

\emph{Equilibria.}
We use a superscript $*$ for equilibrium values and write $s=\varphi/(1+\varphi)$ and
$d(s)=\mu+\gamma s$. At equilibrium, the last two equations of~\eqref{ODE_macro} give
\begin{align}
 \varphi^*&=\frac{\delta_1 X^*+\delta_2 T^*}{\lambda_1},\label{phi_eq}\\
 T^*&=\frac{\sigma}{d(s^*)},\qquad s^*=\frac{\varphi^*}{1+\varphi^*}.\label{T_eq}
\end{align}
In particular, there is always a tumour-free equilibrium. Indeed, for $X^*=0$ the equation
$\lambda_1 s/(1-s)=\delta_2\sigma/d(s)$ has exactly one solution in $[0,1)$, by monotonicity.
The eigenvalue transverse to the invariant plane $X=0$ is $r+\beta s^*>0$. This equilibrium
is therefore unstable. In what follows, \emph{immune control} means persistence at a low,
strictly positive tumour density.

For a positive equilibrium we can use $s\in(0,1)$ as a parameter. Write
\begin{equation}\label{eq:param}
 X(s,\lambda_1)=\frac{1}{\delta_1}
 \left(\frac{\lambda_1s}{1-s}-\frac{\delta_2\sigma}{d(s)}\right),\qquad
 T(s)=\frac{\sigma}{d(s)}.
\end{equation}
For each $\lambda_1>0$, $X(s,\lambda_1)$ is strictly increasing in $s$. Dividing the tumour
balance by $X$ and substituting~\eqref{eq:param}, we obtain the scalar equation
\begin{equation}\label{eq:H}
 H(s,\lambda_1):=r\left(1-\frac{X}{K}\right)+\beta s
              -\frac{\alpha X T(s)}{g_1^2+X^2}=0,
 \qquad X=X(s,\lambda_1).
\end{equation}
Every root in $(0,1)$ gives a positive equilibrium, since $H>0$ whenever $X\le0$. Conversely,
each positive equilibrium determines one such root.

When tumour cells are the sole producers of the messenger ($\delta_2=0$), the ratio
$\Lambda=\lambda_1/\delta_1$ determines the equilibrium relation $\varphi^*=X^*/\Lambda$. In
this case $s^*=X^*/(\Lambda+X^*)$ and~\eqref{eq:H} reduces to
\begin{equation}\label{G_eq}
 r\left(1-\frac{X}{K}\right)+\frac{\beta X}{\Lambda+X}
 -\frac{\alpha\sigma X(\Lambda+X)}
 {(g_1^2+X^2)[\mu\Lambda+(\mu+\gamma)X]}=0 .
\end{equation}
When both populations produce the messenger, the accuracy of this simplification depends on
the equilibrium under consideration. Indeed, for $X^*>0$ and $\Lambda=\lambda_1/\delta_1$ we
have
\[
 \varphi^*=\frac{X^*}{\Lambda}
 \left(1+\frac{\delta_2T^*}{\delta_1X^*}\right).
\]
A small value of $\delta_2/\delta_1$ alone need not justify neglecting T-cell production,
particularly at low tumour burden. We retain both sources of TGF-$\beta$ throughout the
analysis and numerical study below, with the baseline values given in Table~\ref{tab:params}.

\begin{table}[!htbp]
\centering
\caption{Dimensionless parameters of~\eqref{ODE_macro}. The baseline values were chosen to
explore the transition between low tumour burden and tumour escape.}
\label{tab:params}
\begin{tabular}{cll}
\toprule
Parameter & Value & Biological meaning \\
\midrule
$r$        & $0.5$  & Tumour intrinsic growth rate \\
$K$        & $1.0$  & Carrying capacity (normalised) \\
$\alpha$   & $0.9$  & T-cell killing efficacy (Holling III) \\
$g_1$ & $0.15$ & Tumour density at half-maximal killing per T cell \\
$\sigma$   & $0.10$ & T-cell recruitment \\
$\mu$      & $0.15$ & T-cell natural death rate \\
$\beta$    & $0.30$ & TGF-$\beta$ tumour promotion \\
$\gamma$   & $2.0$  & TGF-$\beta$ immune suppression \\
$\delta_1$ & $0.40$ & TGF-$\beta$ production by tumour cells \\
$\delta_2$ & $0.03$ & TGF-$\beta$ production by T cells \\
$\lambda_1$ & varies & TGF-$\beta$ clearance rate \\
\bottomrule
\end{tabular}
\end{table}

\emph{The two folds.}
We denote the low-tumour and escape equilibria by $E_{\rm coex}$ and $E_{\rm esc}$,
respectively, and the intervening saddle by $E_{\rm sad}$, whenever these equilibria coexist.
We write $\lambda_c$ and $\lambda_{\rm upper}$ for the lower and upper fold values in the
continuation parameter $\lambda_1$.

\begin{proposition}[Positive equilibria at the baseline values]\label{prop:folds}
Fix the parameters in Table~\ref{tab:params} except for $\lambda_1>0$.
System~\eqref{ODE_macro} has precisely two saddle-node bifurcations of positive equilibria,
with
\[
 0.1847487<\lambda_c<0.1847488,\qquad
 1.0576546<\lambda_{\rm upper}<1.0576547 .
\]
For $\lambda_c<\lambda_1<\lambda_{\rm upper}$ there are three positive equilibria. In order
of increasing tumour density they are a locally asymptotically stable equilibrium, a saddle
with a one-dimensional unstable manifold, and a locally asymptotically stable equilibrium.
For $0<\lambda_1<\lambda_c$ or $\lambda_1>\lambda_{\rm upper}$ there is a unique positive
equilibrium, which is locally asymptotically stable. At each fold a saddle-node coexists with
a single locally asymptotically stable positive equilibrium.
\end{proposition}

The proof is given in Appendix~\ref{app:folds}. To interpret the diagram, observe that for
fixed $\lambda_1$, $X(s,\lambda_1)$ and $s/(1-s)$ increase with $s$, whereas $T(s)$
decreases. Thus, of the two stable states, the one with the larger tumour burden also has the
higher messenger concentration and the smaller activated T-cell population.

At low clearance rates the only positive equilibrium is the escape state. As clearance
increases through $\lambda_c$, $E_{\rm coex}$ and $E_{\rm sad}$ appear together at
$X^*\simeq0.0926$. At the upper fold, $E_{\rm sad}$ and $E_{\rm esc}$ meet at
$X^*\simeq0.7140$, leaving the low-tumour branch as the only positive equilibrium branch for
larger clearance rates.

For instance, at $\lambda_1=0.30$ the three tumour densities are approximately $0.0425$,
$0.2122$ and $1.2809$. The ratio $\delta_2T^*/(\delta_1X^*)$ of the two contributions to
messenger production is about $0.564$ at $E_{\rm coex}$ and $0.00414$ at $E_{\rm esc}$. Thus,
using~\eqref{G_eq} in place of~\eqref{eq:H} would neglect a substantial source of TGF-$\beta$
on the low-tumour branch at this clearance rate.

\begin{remark}[Messenger-free comparison]\label{rem:phi0-uniqueness}
We remove the messenger equation and set $\varphi=0$ in the two cellular equations. This is a
separate system, since $\varphi=0$ is not invariant under~\eqref{ODE_macro} when
$\delta_1X+\delta_2T>0$. At an equilibrium with $X>0$ we have $T=\sigma/\mu$ and
\begin{equation}\label{phi0_equilibrium}
 r\left(1-\frac{X}{K}\right)(g_1^2+X^2)-\frac{\alpha\sigma}{\mu}X=0.
\end{equation}
For Table~\ref{tab:params}, multiplication by two gives
\[
 F_0(X)=(1-X)(0.0225+X^2)-1.2X=0 .
\]
Since $F_0'(X)=-3X^2+2X-1.2225<0$ and $F_0(0)>0>F_0(1)$, there is precisely one positive
equilibrium. It has $X^*\simeq0.01869$ and $T^*=2/3$. The Jacobian is triangular with
diagonal entries $X^*F_0'(X^*)/[2(g_1^2+X^{*2})]$ and $-\mu$, both negative. Thus the
equilibrium is locally asymptotically stable.

In fact, for these coefficients every solution of the messenger-free system with $X(0)>0$ and
$T(0)\ge0$ converges to this equilibrium. Positivity and boundedness follow from the same
scalar comparisons as in Proposition~\ref{prop:positivity}. Since $T(t)=T^*+(T(0)-T^*)e^{-\mu
t}$, the per capita tumour growth rate
\[
 \frac{\dot X}{X}=\frac{F_0(X)}{2(g_1^2+X^2)}
             -\frac{\alpha X}{g_1^2+X^2}\bigl(T(t)-T^*\bigr)
\]
converges uniformly as a function of $X$ on every bounded interval to the first term on the
right. Fix $0<\varepsilon<X^*$ and an upper bound $B>X^*+\varepsilon$ for $X(t)$. Since $F_0$
is strictly decreasing, there are $c_\varepsilon>0$ and $t_\varepsilon$ such that, for $t\ge
t_\varepsilon$,
\[
 \frac{\dot X}{X}\ge c_\varepsilon\quad\text{if }0<X\le X^*-\varepsilon,
 \qquad
 \frac{\dot X}{X}\le -c_\varepsilon\quad\text{if }X^*+\varepsilon\le X\le B .
\]
Integrating these inequalities for $\log X$ shows that $X(t)$ enters
$[X^*-\varepsilon,X^*+\varepsilon]$ in finite time and remains there. Letting $\varepsilon$
tend to zero proves the assertion.
\end{remark}

\begin{figure}[!htbp]
\centering
\includegraphics[width=1.0\textwidth]{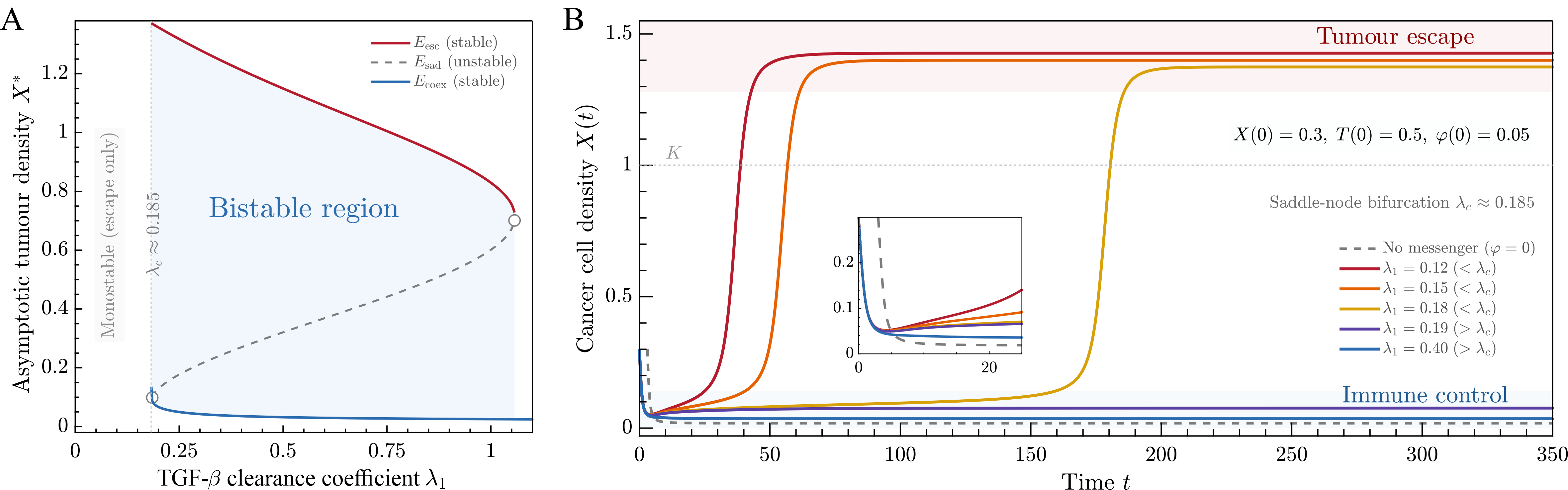}

\caption{Effect of messenger clearance. \textbf{A.} Positive equilibria of~\eqref{ODE_macro}.
Solid curves denote stable equilibria, the dashed curve denotes the saddle, and open circles
mark the folds. Shading indicates the bistable interval. \textbf{B.} Tumour density for
$\lambda_1=0.12,0.15,0.18,0.19,0.40$ and $(X(0),T(0),\varphi(0))=(0.30,0.50,0.05)$. The
dashed curve gives the messenger-free comparison with the same initial cell densities. The
inset shows the initial decline. Other parameters are as in Table~\ref{tab:params}.}
\label{fig:bifurcation}
\end{figure}

\begin{figure}[!htbp]
\centering
\includegraphics[width=1.0\textwidth]{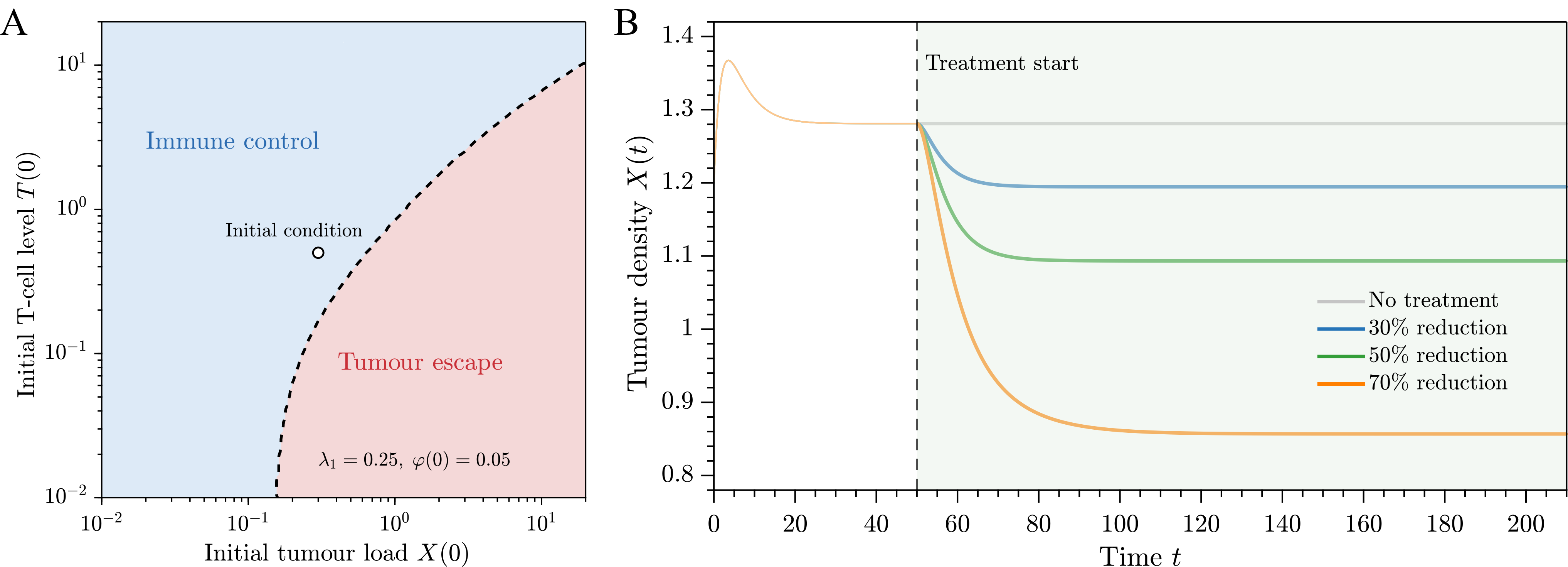}

\caption{Dependence on initial data and on messenger production. \textbf{A.} Outcomes for
initial cell densities $(X_0,T_0)$ at $\lambda_1=0.25$ and $\varphi_0=0.05$. Blue and pink
denote immune control and escape. The dashed curve is the $0.5$ contour of the smoothed
terminal tumour density. The open circle marks $(0.30,0.50)$. \textbf{B.} At $\lambda_1=0.30$
and initial state $(1.20,0.05,5.00)$, we replace $\delta_1$ by $(1-\varepsilon)\delta_1$ at
$t=50$, with $\varepsilon=0,0.3,0.5,0.7$ (grey, blue, green and orange). Other parameters are
as in Table~\ref{tab:params}.}
\label{fig:basin}
\end{figure}

\emph{Numerical continuation and time-dependent simulations.}
We compute equilibria from the polynomial obtained by clearing denominators in~\eqref{eq:H}
and locate the folds by scanning and bisection. Time integrations use adaptive solvers with
relative and absolute tolerances $(10^{-9},10^{-11})$, except in
Figure~\ref{fig:bifurcation}B, where they are $(10^{-10},10^{-12})$, and
Figure~\ref{fig:basin}A, where they are $(10^{-8},10^{-10})$. The integration horizon is
$t=5000$ for parameter sweeps. The time series cover the shorter intervals shown on their
axes.

Figure~\ref{fig:bifurcation}A shows the positive equilibria as functions of the clearance
rate. Panel~B complements the diagram by following trajectories from a common initial state.
The initial decrease in tumour density is similar for several of the clearance rates,
although the subsequent evolution differs markedly. At $\lambda_1=0.18$, just below the lower
fold, the tumour density remains low for a long time before rising to the escape state. At
$\lambda_1=0.19$ the trajectory approaches the low-tumour equilibrium, although a stable
escape equilibrium still exists.

Within the bistable interval, the equilibrium diagram alone cannot tell us which of the two
stable states will be approached from given initial data. Figure~\ref{fig:basin}A illustrates
this dependence at $\lambda_1=0.25$ in the plane $\varphi(0)=0.05$. The saddle has a
two-dimensional stable manifold. Wherever this manifold intersects the plane transversely,
their intersection is locally a curve. The contour separating the two computed outcomes is
consistent with such a section, although its construction from terminal tumour densities does
not determine the invariant manifold itself.

In Figure~\ref{fig:basin}B the trajectory approaches the escape state before the change at
$t=50$. Reducing the production rate $\delta_1$ lowers the eventual tumour burden in all
three simulations. Even the largest reduction considered leads to a high-tumour state, with
$X$ close to $0.857$ at the end of the simulation. Thus, for these initial data, the decrease
in tumour burden is compatible with persistence of the escape regime.

\begin{figure}[!htbp]
\centering
\includegraphics[width=1.0\textwidth]{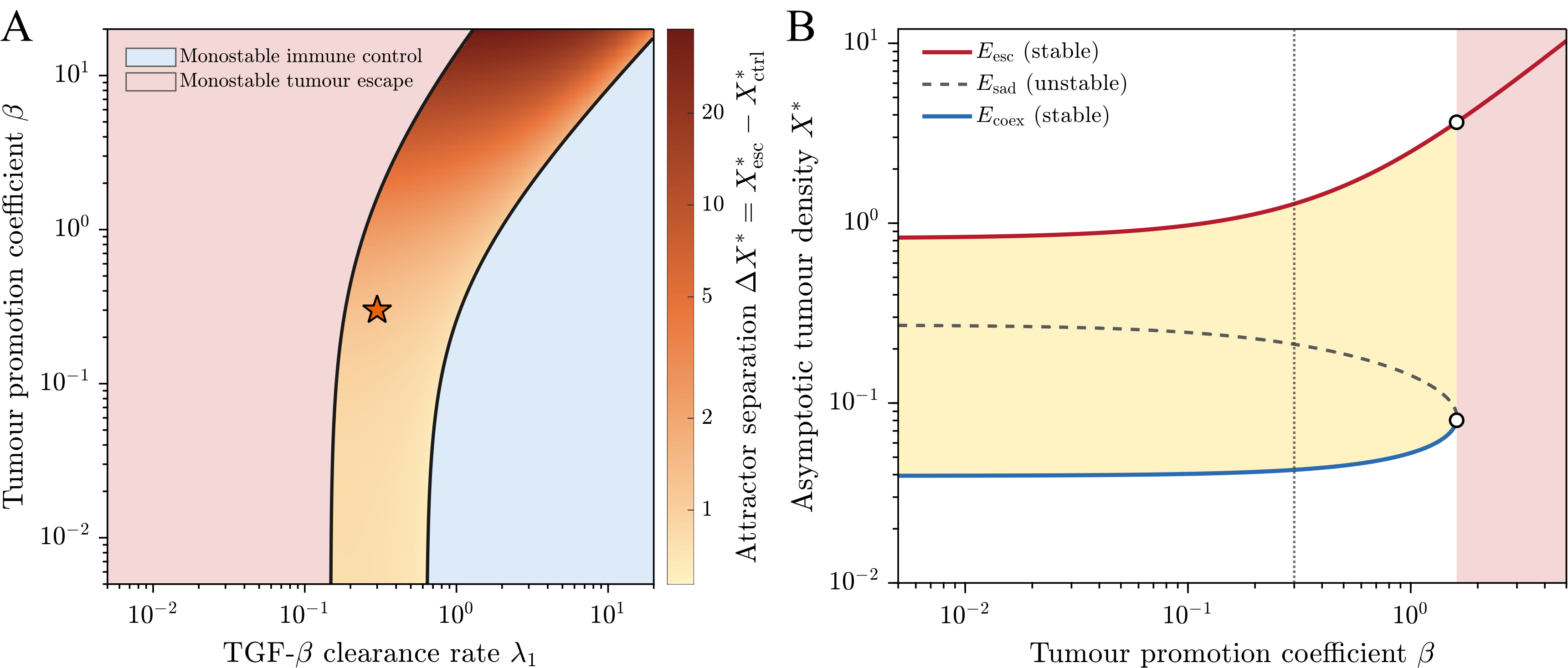}

\caption{Numerical continuation in clearance and tumour promotion. \textbf{A.} The solid
curves mark folds. Between them the colour scale estimates $\Delta X^*=X^*_{\rm esc}-X^*_{\rm
ctrl}$ from the initial states $(1.20,0.05,5.00)$ and $(0.05,0.50,0.01)$, where $X^*_{\rm
ctrl}$ is the tumour density at $E_{\rm coex}$. Outside this region pink and blue indicate
escape and control, respectively. The star marks $(\lambda_1,\beta)=(0.30,0.30)$. \textbf{B.}
Equilibria at $\lambda_1=0.30$. Open circles mark the last sampled low-tumour equilibrium
before the fold and the escape equilibrium at the same $\beta$. The dotted line marks
$\beta=0.30$. Remaining parameters are as in Table~\ref{tab:params}.}
\label{fig:phase_diagram}
\end{figure}

We next vary the tumour promotion coefficient $\beta$ as well as $\lambda_1$. Both computed
folds move towards higher clearance rates as $\beta$ increases
(Figure~\ref{fig:phase_diagram}A). On the slice $\lambda_1=0.30$, the low-tumour equilibrium
and the saddle coalesce at $\beta_{\rm upper}\simeq1.612$ (panel~B). Only the escape branch
is detected beyond this fold in the sampled range.

\emph{Relaxation near the lower fold.}
Let $\zeta_1,\zeta_2,\zeta_3$ be the eigenvalues of the Jacobian of~\eqref{ODE_macro} at
$E_{\rm coex}$. We denote the spectral abscissa by $\rho=\max_j\operatorname{Re}\zeta_j$ and,
for $\rho<0$, the linear relaxation time by $\tau=1/|\rho|$. For each sampled value of
$\gamma$ let $\lambda_{1,c}$ denote the lower fold, so that $\lambda_{1,c}=\lambda_c$ for
$\gamma=2$. We use $\tau_{\rm ref}=5000/\log(10^8)\simeq271.4$ as a reference time constant.
A unit exponential with this time constant decays to $10^{-8}$ by $t=5000$.

\begin{figure}[!htbp]
\centering
\includegraphics[width=1.0\textwidth]{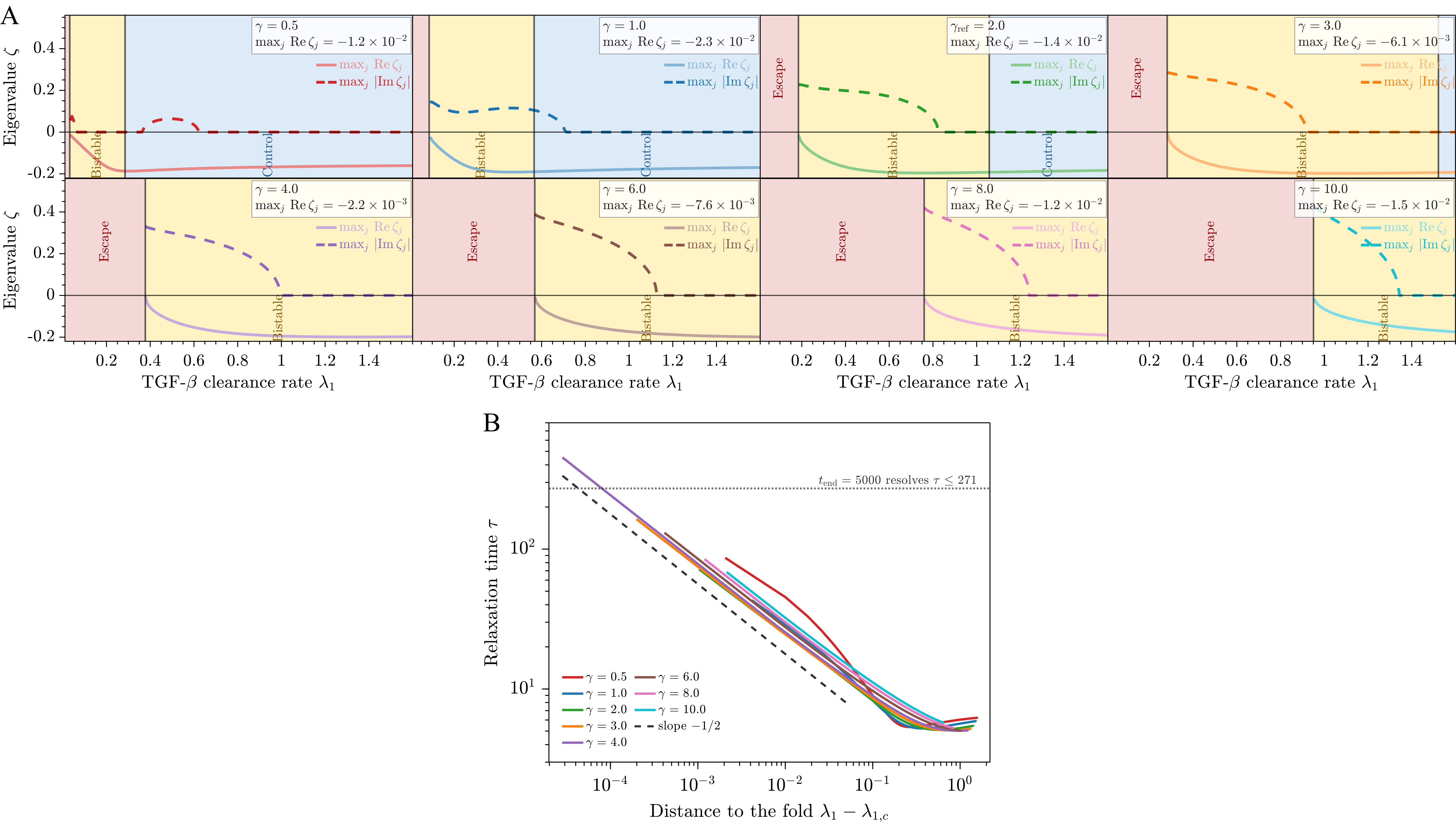}

\caption{Local stability and relaxation on the low-tumour branch. \textbf{A.} Solid and
dashed curves give $\rho$ and $\max_j|\operatorname{Im}\zeta_j|$, respectively, for
$\gamma=0.5,1,2,3,4,6,8,10$. Boxed values are the maxima of $\rho$ over each sample. Pink,
yellow and blue indicate escape, bistability and control. \textbf{B.} Relaxation time versus
distance from the lower fold. Colours identify $\gamma$ as in A. The dashed line has slope
$-1/2$ and the dotted line marks $\tau_{\rm ref}$. Remaining parameters are as in
Table~\ref{tab:params}.}
\label{fig:hopf_eigenvalues}
\end{figure}

In Figure~\ref{fig:hopf_eigenvalues}A, $\rho$ is negative at every sampled equilibrium. For
$\gamma=0.5$ a complex conjugate pair occurs on two disjoint intervals of the sample. For
each of the other seven values of $\gamma$ we detect one such interval. All eight branches
have real spectra at the largest clearance rates shown.

For the baseline parameters, the scaling of the relaxation time near the lower fold follows
from the proof in Appendix~\ref{app:folds}. Let $s_c$ denote the value of $s$ at this fold.
Along the equilibrium curve, $\lambda_1-\lambda_c$ has a quadratic zero at $s_c$, whereas the
determinant in~\eqref{eq:detslope} has a simple zero there since $H_s=0$ and $H_{ss}\ne0$ at
the fold. Two eigenvalues stay away from the imaginary axis and the third tends to zero.
Hence on the stable branch $\tau$ is asymptotic to a positive constant times
$(\lambda_1-\lambda_c)^{-1/2}$.

Figure~\ref{fig:hopf_eigenvalues}B compares the computed relaxation times with this scaling
for each sampled value of $\gamma$, using the corresponding lower fold. On a uniform grid of
200 clearance rates from $0.01$ to $1.60$, including the endpoints, a fit of
$\log\tau$ against $\log(\lambda_1-\lambda_{1,c})$ at the first ten sampled points above each
fold gives eight slopes with mean $-0.4925$ and standard deviation $0.0317$ (divisor eight).
These fits describe linear relaxation near the stable equilibrium. The long transient
observed below the fold in Figure~\ref{fig:bifurcation}B occurs after that equilibrium has
disappeared and is outside the scope of the linearisation.

\begin{remark}\label{rem:numerical_status}
Proposition~\ref{prop:folds} concerns the positive equilibria of~\eqref{ODE_macro} with only
$\lambda_1$ varying. The basin sections and the sweeps in $\beta$ and $\gamma$ are numerical.
Local stability does not exclude other attractors, and the closure gives no conclusion about
bifurcations of the full kinetic system.
\end{remark}

\FloatBarrier
\section{Discussion and perspectives}\label{Sec:5}

\emph{Comparison with tumour--immune models.}
At the macroscopic level, system~\eqref{ODE_macro} belongs to the class of nonlinear
tumour--immune interaction models studied by Kuznetsov et al.~\cite{KUZ94} and subsequently
extended to include immunotherapy~\cite{KP98}. Models of immune evasion and vaccine response
have incorporated TGF-$\beta$ explicitly~\cite{AJK04,WL12}. Our starting point is the balance
of encounters at the cellular and messenger scales.

The derivation singles out two assumptions whose effects can be examined separately. The
dependence of the encounter rate on tumour density in~\eqref{eq:killing} accounts for the
weak effect of immune killing at low tumour burden. This feature persists in the absence of
the messenger. The feedback through TGF-$\beta$ affects both the growth of the tumour and the
size of the activated T-cell population. For the coefficients of Table~\ref{tab:params},
removing this feedback leaves a single positive equilibrium attracting all solutions with
$X(0)>0$, whereas retaining it allows two locally attracting states to coexist.

\emph{Scope of the comparison.}
At equilibrium the concentration is constrained by~\eqref{phi_eq}. Substituting that relation
into the cellular equations gives exactly the cellular components of the equilibria of the
three-dimensional model.
Removing the messenger altogether changes the equilibrium equations. Thus the comparison
identifies an effect of feedback on the number of equilibria. Stability and relaxation, on
the other hand, depend on the evolution equations, and we have used the full
three-dimensional Jacobian to study them.

\emph{Limitations of the present model.}
Spatial homogeneity leaves out tissue architecture, infiltration barriers and concentration
gradients. The monokinetic closure suppresses variations of activity within each population.
Moreover, only one messenger is modelled dynamically, and the parameters have not been
estimated from experimental or clinical data. In particular, the two clearance thresholds
describe the dynamics of the specified model and have no direct clinical interpretation.
These restrictions suggest several directions for further work.

\subsection{From spatial homogeneity to spatial dynamics}\label{Sec:5.1}

One way to introduce space is to let $\bx\in\Sigma\subset\R^d$ and $\bv\in\R^d$ denote
position and velocity. The unknowns then take the form
\[
 f_i=f_i(t,\bx,\bv,u),\qquad \vf_j=\vf_j(t,\bx).
\]
Let $M_i>0$ denote the mass of a particle in the $i$-th FS, $\F_i$ the effective force, and
$\mathcal I_i$ the spatial counterpart of the interaction operator in~\eqref{structure}. A
possible transport equation is
\begin{equation}\label{transport}
 \p_t f_i+\bv\cdot\nabla_{\bx} f_i+
 \frac{1}{M_i}\nabla_{\bv}\cdot\bigl(\F_i[f,\vf] f_i\bigr)
 =\mathcal I_i[f,\vf].
\end{equation}
For a force independent of velocity, the third term reduces to
$M_i^{-1}\F_i\cdot\nabla_{\bv}f_i$. For a diffusible messenger with diffusivity $\kappa_j>0$,
the local counterpart of the second equation in~\eqref{structure} would be
\[
 \p_t\vf_j-\kappa_j\Delta_{\bx}\vf_j=
 \sum_{k=1}^n\int_{\R^d\times D_u}
 \nu_{jk}(w_j,u)s_{jk}(w_j,u)f_k(t,\bx,\bv,u)\,d\bv\,du
 -\lambda_j\vf_j .
\]
This choice assumes that production is local in space and independent of cell velocity. In a
bounded tissue domain the model would also require boundary conditions for cell motion and
messenger transport.

In immuno-oncology one could then distinguish regions that T cells can infiltrate from
regions in which their access to tumour cells is restricted. A soluble factor produced in
either region may diffuse into the other. The geometry of the domain and the relative rates
of cell motion, diffusion and clearance would thus enter the problem of tumour control.

Analytically, one has to combine transport in $(\bx,\bv)$ with nonlocal interactions in
activity, while preserving positivity and obtaining suitable a priori bounds. A macroscopic
description would require a choice of scaling for both cell motion and messenger diffusion.
The resulting fluxes would have to be derived together with the production and response terms
that couple the two populations to the messenger.

\subsection{Dynamics on networks}\label{Sec:5.2}

Alternatively, we may localise the populations on a network. At each node $\ell=1,\ldots,N$,
the unknowns $f_{i\ell}(t,u)$ and $\vf_{j\ell}(t)$ describe the activity distribution of the
$i$-th FS and the density of the $j$-th MFS. Within a node the balance equations have the
form~\eqref{structure}. Active particles may migrate between nodes at rates depending on
their activity, while messengers may spread along different edges or at different rates.

For example, consider compartments of equal volume and let $a^i_{\ell r}(u)$ be the rate at
which a particle of the $i$-th FS moves from node $\ell$ to node $r$ without changing its
activity. The corresponding contribution to the equation for $f_{i\ell}$ is
\[
 \sum_{r\ne\ell}\bigl[a^i_{r\ell}(u)f_{ir}(t,u)
                      -a^i_{\ell r}(u)f_{i\ell}(t,u)\bigr].
\]
Summing over the nodes cancels these terms, even for directed migration. The redistribution
may nevertheless alter total messenger production if secretion rates differ between
compartments.

In immunology, the nodes may represent tissue compartments or vascularly connected regions.
In epidemiology, they may represent geographical regions or mobility hubs, and the messengers
may convey local alerts. A natural question is how differences between the two transport
networks affect the persistence of locally stable states.

\subsection{Macroscopic limits and open analytical problems}\label{Sec:5.3}

The moment equations in Section~\ref{Sec:3.4} suggest retaining the mean and variance of the
activity in addition to the size of each population. The killing term
in~\eqref{eq:killing-integral} illustrates what can be lost when a single activity is
assigned to all activated T cells.

\emph{The effect of heterogeneity on immune killing.}
Fix a T-cell distribution of mass $T>0$ and denote by $V$ the activity of a cell sampled from
the normalised distribution $f_2(t,v)\,dv/T$. Vary the tumour density $X$ while keeping this
distribution fixed. Since $h$ and $k$ are bounded and both vanish at zero, dominated
convergence gives
\[
 \lim_{X\downarrow0}\frac{\mathcal K(X,f_2)}{T X^2}
     =\mathbb E[k(V)h(V)],\qquad
 \lim_{X\to\infty}\frac{\mathcal K(X,f_2)}{T}
     =\mathbb E[k(V)] .
\]
Could one choose a single representative activity to reproduce both limits? For the functions
in Section~\ref{Sec:4.1}, write
\[
 k(v)h(v)=\Psi(k(v)),\qquad
 \Psi(y)=\frac{\eta_0 g\, y^2}{\widetilde\alpha+(g-1)y},
 \quad 0\le y<\widetilde\alpha .
\]
The function $\Psi$ is strictly convex, since
\[
 \Psi''(y)=
 \frac{2\eta_0g\,\widetilde\alpha^2}
      {(\widetilde\alpha+(g-1)y)^3}>0 .
\]
If the activity distribution is nondegenerate, strict monotonicity of $k$ and Jensen's
inequality give
\[
 \mathbb E[k(V)h(V)]>\Psi\bigl(\mathbb E[k(V)]\bigr).
\]
Consequently, any representative activity $\bar u_2$ matching the saturation level, $k(\bar
u_2)=\mathbb E[k(V)]$, underestimates the leading coefficient of immune killing at low tumour
density. This comparison holds for fixed microscopic coefficients and a fixed activity
distribution. It gives no estimate of the displacement of the folds when the distribution
itself evolves.

\emph{Well-posedness and long-time dynamics.}
Even in the homogeneous setting, the operators in~\eqref{structure} combine nonlocal
interactions in activity with nonlinear dependence on the distributions and scalar
concentrations. A first question is which bounds on the rates and which continuity
assumptions on this dependence ensure existence, uniqueness, positivity and continuous
dependence on the data. A formulation in spaces of measures would accommodate deterministic
transitions as well as distributed recruitment.

A second question concerns the persistence of the two stable equilibria and the saddle when
the activity distributions evolve. Do the kinetic equations admit corresponding stationary
distributions? If so, does the stable manifold of a saddle separate the basins of the two
attracting states in a suitable space of distributions?

\emph{Fast messenger dynamics.}
There are two distinct ways of making the messenger respond rapidly. If we increase
$\lambda_1$ at fixed production rates,~\eqref{eq:history} and the bounds in
Proposition~\ref{prop:positivity} give
\[
 0\le\varphi(t)\le e^{-\lambda_1 t}\varphi(0)
        +\frac{\delta_1M_X+\delta_2M_T}{\lambda_1},
\]
where $M_X$ and $M_T$ are the bounds in the proof of that proposition. Thus for fixed initial
data the messenger concentration tends to zero uniformly for $t\ge t_0>0$.

If production and clearance are accelerated by the same factor, the last equation
of~\eqref{ODE_macro} becomes
\[
 \varepsilon\dot\varphi=P_1(t)-\lambda_1\varphi,\qquad
 P_1(t)=\delta_1 X(t)+\delta_2 T(t),\qquad 0<\varepsilon\ll1 .
\]
For fixed initial data the cellular bounds are independent of $\varepsilon$. The first two
equations then give $|\dot P_1|\le C$ with $C$ independent of $\varepsilon$, since the
response to $\varphi$ is bounded. Applying variation of constants to $\varphi-P_1/\lambda_1$
yields
\[
 \left|\varphi(t)-\frac{P_1(t)}{\lambda_1}\right|
 \le e^{-\lambda_1t/\varepsilon}
     \left|\varphi(0)-\frac{P_1(0)}{\lambda_1}\right|
     +\frac{C\varepsilon}{\lambda_1^2}.
\]
After the initial transient the messenger tracks the current production rate divided by the
clearance rate. The resulting quasi-steady approximation retains the feedback and,
by~\eqref{phi_eq}, preserves the equilibrium equations exactly. Comparing the long-time
dynamics near a fold requires more than this estimate on the messenger concentration.

\subsection{Active systems with messengers beyond immunology}\label{Sec:5.4}

A simple example outside immunology is provided by opinion dynamics with mediated
information. The activity $u$ represents the opinion of an individual, while a messenger
records information collected from the population and made available to its members. Suppose,
for instance, that $u\in[-1,1]$ and two signals convey the views expressed on either side of
the origin. Taking the two production weights in~\eqref{production_messenger} proportional to
$\max\{u,0\}$ and $\max\{-u,0\}$ distinguishes a population concentrated near zero from one
equally divided between the two extremes, even though both may have the same mean opinion.

The distinction between perception and response made in Section~\ref{Sec:2.2} is useful here.
The production weights and clearance rates determine which opinions are represented in the
signals and for how long. The kernels $\cB_{ij}$ describe how each individual responds to the
information received.

A related question concerns \emph{state- and distribution-dependent interaction domains}.
In~\eqref{transition}, the encounter rate $\eta_{ik}[f_i,f_k]$ may already depend on the
activity distributions. The application uses this dependence through $n_1(t)$. A model with
restricted perception could instead make the encounter rate depend on the mass within a
neighbourhood of the candidate's activity. The perception of a signal may be restricted in a
different way, since the interaction rate $\mu_{ij}(u,w_j)$ already distinguishes particles
according to their sensitivity to a given messenger.

Finally, the \emph{interaction laws themselves} may evolve through learning or regulation.
Prescribing how a kernel depends on the present distributions is one possibility. If past
exposure changes the response to future signals, one may also need an evolution equation for
the kernel itself. Such an equation must preserve nonnegativity and, for the transition laws,
the normalisations~\eqref{A-normalization} and~\eqref{B-normalization}. Whether the
adaptation is slow enough to justify keeping the kernels fixed over a given time interval is
then a separate question.

In each case one may ask which features of the interaction laws can be inferred from
population data. In the tumour--immune example,~\eqref{micro_macro} shows that the encounter
rate $\eta_1$ and the destruction coefficient $d_1$ enter the macroscopic equations only
through their product. A change in one can be offset by a reciprocal change in the other,
leaving every trajectory of~\eqref{ODE_macro} unchanged. Distinguishing the two would require
information at the level of encounters.

\emph{Final perspective.}
In the tumour--immune system the clearance rate enters the balance of a single soluble
factor. It is nevertheless the parameter that determines, for the constitutive laws and
baseline values considered here, the interval of coexistence of the two stable positive
equilibria. The comparison of killing rates in Section~\ref{Sec:5.3} indicates where the
kinetic description may make a difference. Activities that account for the response at high
tumour density need not account for it at low density. Understanding how this difference
affects the transition between control and escape requires following the evolution of the
activity distributions themselves.

\appendix

\section{Positive equilibria and their stability}\label{app:folds}

We prove Proposition~\ref{prop:folds}. In this appendix we write $\lambda=\lambda_1$,
$p=\delta_1$ and $q=\delta_2$. In particular, $q=0.03$ throughout the equilibrium count. We
treat the fixed numerical entries of Table~\ref{tab:params} as exact rational numbers.

\subsection{Counting positive equilibria}\label{app:count}

Set $D=p(1-s)d(s)$ and $N=\lambda s d(s)-q\sigma(1-s)$, so that $X=N/D$ in~\eqref{eq:param}.
Clearing denominators in~\eqref{eq:H} gives the polynomial
\begin{equation}\label{eq:poly}
 P(s,\lambda)=
 \bigl[(r+\beta s)D-rN/K\bigr]\bigl(g_1^2D^2+N^2\bigr)
 -\alpha\sigma p(1-s)ND .
\end{equation}
Indeed, $P=D^3(g_1^2+X^2)H$ on $0<s<1$. The degree in $s$ is seven, with leading coefficient
$-\beta p\gamma^3(g_1^2p^2+\lambda^2)$. Since $P(0,\lambda)>0>P(1,\lambda)$ for $\lambda>0$,
the number of roots in $(0,1)$ can change only at a multiple root.

For clarity, we give the rational sign computations used to locate all such changes. For a
polynomial $Q$ of degree $k$, let $V_Q(a,b)$ denote the number of sign changes in the
coefficients, in ascending order and omitting zeros, of
\[
 (1+z)^k Q\left(\frac{a+bz}{1+z}\right).
\]
For $b=\infty$ we use $Q(a+z)$. By Descartes' rule of signs, a variation of zero or one gives
the exact number of roots in $(a,b)$ counted with multiplicity.

Let $R(\lambda)=\lambda^{-6}\operatorname{disc}_s P$. Substitution of the parameters
in~\eqref{eq:poly} gives a polynomial $R$ of degree 15. The following sign counts use
rational arithmetic. None of the finite endpoints is a zero of the polynomial being tested.
\[
\begin{array}{@{}c@{\quad}ccccc@{}}
 (a,b)&(0,0.10)&(0.10,0.15)&(0.15,0.30)&(0.30,2)&(2,\infty)\\
 \midrule
 V_R(a,b)&0&1&1&1&0
\end{array}
\]
For $P(\cdot,\lambda)$ we obtain
\[
\begin{array}{@{}c@{\qquad}ccc@{}}
 &\multicolumn{3}{c}{V_{P(\cdot,\lambda)}(a,b)}\\
 \lambda &(0,0.15)&(0.15,0.4)&(0.4,1)\\
 \midrule
 0.10&0&0&1\\
 0.15&0&0&1\\
 0.30&1&1&1\\
 2&1&0&0
\end{array}
\]
These computations can be reproduced directly from~\eqref{eq:poly}. The discriminant equals
$-\operatorname{Res}_s(P,\p_sP)/\operatorname{lc}_s(P)$, where $\operatorname{lc}_s$ denotes
the leading coefficient in $s$. For $Q(y)=\sum_{i=0}^k c_i y^i$, the coefficients to be
tested on a finite interval are those of $\sum_i c_i(a+bz)^i(1+z)^{k-i}$. Substitution of the
endpoints in Proposition~\ref{prop:folds} gives opposite signs of $R$ in each of the two
indicated brackets.

It follows that the discriminant has precisely three simple positive zeros. At a simple zero
of the discriminant, the polynomial has just one double root and all its other roots are
simple. To see this, the nullity of the Sylvester matrix of $P$ and $\p_sP$ equals the degree
of their greatest common divisor. Nullity at least two would force the determinant and its
first derivative to vanish. The double root is real since the coefficients are real.

At a double root in $(0,1)$, $H_{ss}\ne0$ because the factor multiplying $H$ in $P$ is
positive. We also have $H_\lambda<0$. Indeed, if
\[
 G(X,s)=r(1-X/K)+\beta s-\frac{\alpha X\sigma}{(g_1^2+X^2)d(s)},
\]
then $H=G(X(s,\lambda),s)$. At a root in $(0,1)$ we have $X>0$, whence $G_s>0$, $X_s>0$ and
$X_\lambda>0$. Thus $H_s=0$ implies
$G_X<0$ and $H_\lambda=G_X X_\lambda<0$. The implicit function theorem now gives $\lambda$ as
a function of $s$ with $\lambda^\prime=0$ and $\lambda^{\prime\prime}=-H_{ss}/H_\lambda\ne0$.
Thus the number of roots changes by two. The first discriminant zero, in $(0.10,0.15)$,
therefore corresponds to a double root outside $(0,1)$. The other two give the changes from
one to three and from three to one. Since $H_\lambda<0$ at the two folds, and $H$ is positive
at $s=0$ and negative near $s=1$,
the first change occurs at a local minimum of $H$ and the second at a local maximum. This
also identifies the branches that meet at each fold.

\subsection{The linearisation and the saddle-node conditions}\label{app:stability}

Write $U=(X,T,\varphi)$ and denote the vector field in~\eqref{ODE_macro} by $F$. At a
positive equilibrium put
\[
 a=\p_X F_1,\qquad b=\frac{\alpha X^2}{g_1^2+X^2},\qquad
 c=\beta X(1-s)^2,\qquad e=\gamma T(1-s)^2,\qquad d=d(s).
\]
The Jacobian and its characteristic polynomial are
\begin{equation}\label{eq:jac}
 J=\begin{pmatrix}
 a&-b&c\\
 0&-d&-e\\
 p&q&-\lambda
 \end{pmatrix},\qquad
 \chi(z)=(z-a)\bigl[(z+d)(z+\lambda)+eq\bigr]-p\bigl[c(z+d)+be\bigr].
\end{equation}
Put $S=d+\lambda$ and $M=d\lambda+eq$. Differentiating~\eqref{eq:param} gives
$X_s=M/[pd(1-s)^2]$. Since $F_1=XH$ along the parametrisation and $H=0$ at equilibrium,
differentiation at fixed $\lambda$ gives $XH_s=aX_s-bT_s+c/(1-s)^2$, where $T_s=-\gamma T/d$.
Hence
\begin{equation}\label{eq:detslope}
 \det J=aM+p(cd+be)=Xpd(1-s)^2 H_s .
\end{equation}
Thus the sign of $H_s$ determines the sign of the determinant.

If $\det J>0$, then $\chi(0)<0$. When $a>0$ we also have $\chi(a)=-p[c(a+d)+be]<0$. In either
case $\chi$ has a real root
$z_+>\max\{0,a\}$. The other two roots have positive product and sum $a-S-z_+<0$, so both
have negative real parts.

Suppose now that $\det J\le0$. Then $A=-a>0$. At equilibrium $pX+qT=\lambda s/(1-s)$, and the
baseline values satisfy $\beta\le\gamma$. Consequently
\[
 pc\le\beta\lambda s(1-s)<d\lambda,\qquad
 eq\le\gamma\lambda s(1-s)<d\lambda .
\]
In particular $M>pc$ and $S^2>M$. Writing $\chi(z)=z^3+a_1 z^2+a_2 z+a_3$ gives
\[
 a_1=A+S,\qquad a_2=M+AS-pc,\qquad a_3=-\det J .
\]
The first two coefficients are positive and
\[
 a_1a_2-a_3=(A+S)(M-pc)+A\bigl[(A+S)S-M\bigr]+p(cd+be)>0.
\]
For $\det J<0$ the Routh--Hurwitz criterion gives local asymptotic stability. For $\det J=0$
there is a simple zero eigenvalue and both remaining eigenvalues have negative real parts. At
simple roots the signs of $H_s$ alternate, starting with a negative sign. Since $X_s>0$, this
gives the stated stability in order of increasing tumour density.

Finally, along $U(s,\lambda)=(X(s,\lambda),T(s),s/(1-s))$ one has
\[
 F(U(s,\lambda),\lambda)=(XH,0,0).
\]
At either double root, $U_s$ spans $\ker J$. If $w$ is a nonzero left nullvector, then
$w_1\ne0$ because the lower right block of $J$ has determinant $M>0$. Differentiating the
identity once in $\lambda$ and twice in $s$ and multiplying by $w^\top$ gives
\[
 w^\top F_\lambda=w_1 XH_\lambda\ne0,\qquad
 w^\top D_U^2F[U_s,U_s]=w_1 XH_{ss}\ne0 .
\]
These are the transversality and quadratic nondegeneracy conditions for a saddle-node
bifurcation. This completes the proof of Proposition~\ref{prop:folds}.\hfill$\square$

\section*{Code availability}

The MATLAB and Python scripts and numerical records for
Figures~\ref{fig:bifurcation}--\ref{fig:hopf_eigenvalues} are available at
\url{https://github.com/renee29/TFGBeta-KTAP-Simulations-07-2026}. Version~1.0.1 of the
software is archived on Zenodo under the MIT licence~\cite{TFGBeta26}.

\section*{Conflict of interest}

The authors declare no conflict of interest.

\section*{Acknowledgements}

This work was partially supported by the María Zambrano Senior grant funded by the Spanish
Ministerio de Universidades and Next-Generation EU (R.F.), and by Grant C-EXP-265-UGR23
funded by the Consejería de Universidad, Investigación e Innovación and the ERDF/EU Andalucía
Programme. The authors acknowledge support from Grant PID2022-137228OB-I00 funded by the Spanish
Ministerio de Ciencia, Innovación y Universidades (MICIU/AEI/10.13039/501100011033) and the
ERDF/EU, and from the Modeling Nature (MNat) Research Unit (project QUAL21-011).

\end{document}